\documentclass[aps,prb,reprint,floatfix,superscriptaddress,longbibliography]{revtex4-2}
\usepackage{amsmath,amssymb,bm,graphicx}
\usepackage{tikz}
\usepackage[colorlinks=true,allcolors=blue]{hyperref}

\newcommand{\av}[1]{\left\langle #1\right\rangle_\theta}
\newcommand{\dd}{\mathrm{d}}
\newcommand{\ii}{\mathrm{i}}
\begin{document}
\title{Electronic echoes in two-dimensional Fermi liquids: Nonlinear response and Fermi-surface memory}
\author{Daniel G. Barci}
\affiliation{Departamento de Física Teórica, Universidade do Estado do Rio de Janeiro, Rua São Francisco Xavier 524, 20550-013 Rio de Janeiro, RJ, Brazil}
\author{Rui Aquino}
\affiliation{ICTP South American Institute for Fundamental Research, São Paulo, SP, Brazil}
\date{\today}

\begin{abstract}
During collisionless phase mixing, a Fermi liquid retains the phase information of an initial density perturbation in the angular structure 
of its Fermi-surface deformation. Electronic echoes provide a means of recovering this information through nonlinear density spectroscopy. 
We investigate this phenomenon in a two-dimensional Fermi liquid subjected to two spatially modulated pulses. Using nonlinear bosonization, we derive the fully retarded three-point density susceptibility and show that it factorizes into the noninteracting susceptibility and three linear dielectric factors. We identify two distinct contributions to the nonlinear density response, originating from the refocusing of particle-hole excitations and the coherent mixing of zero-sound modes. We introduce an angular fidelity to quantify the reconstruction of the initial Fermi-surface deformation and derive its dependence 
on the Landau interaction parameter. By tailoring the temporal profile of the excitation pulses, we demonstrate how the collective contribution 
can be selectively suppressed, allowing controlled recovery of the angular deformation. Our results establish electronic echoes as a spectroscopic probe of dynamical memory and angular correlations in Fermi liquids.
\end{abstract}
\maketitle

\section{Introduction}

The Fermi surface is a central object in the description of the electronic properties of metals. Several experimental techniques probe its different aspects. Angle-resolved photoemission spectroscopy (ARPES) probes the momentum-resolved one-particle spectral function, providing information on the geometry of the Fermi surface and the quasiparticle dispersion~\cite{Damascelli2003,Sobota2021}. Other techniques are based on quantum oscillations in magnetization and transport~\cite{Mercure2010}. They provide complementary information on extremal orbit areas, cyclotron masses, and quantum lifetimes~\cite{Shoenberg1984,macedo2026}. Moreover, time-resolved ARPES extends photoemission to the study of nonequilibrium electronic structure~\cite{Boschini2024}. In this paper, we show how complementary information about the dynamics of the Fermi surface can be obtained from nonlinear density spectroscopy~\cite{Liu2024}.

A spatially modulated density perturbation excites a continuum of particle-hole excitations and, depending on the interactions, collective modes. During collisionless evolution, quasiparticles at different points of the Fermi surface accumulate different phases. This process, known as phase mixing, transfers the deformation to progressively higher angular harmonics. The density modulation can consequently decay while phase information remains encoded in the angular distribution of the deformation. The recovery of this information is the physical basis of the electronic echoes considered here.

Echo phenomena have a long history in physics, beginning with spin echoes in magnetic resonance~\cite{Hahn1950} and extending to nonlinear optics~\cite{Kurnit1964} and plasma physics~\cite{Gould1967,Malmberg1968}. In a collisionless plasma, nonlinear mixing of two perturbations produces a delayed signal through the refocusing of the phases accumulated during the evolution. Related effects have been investigated theoretically in graphene in the acoustic plasmon regime~\cite{Jablan2023}. In quantum systems, studies of polarization echoes and the Loschmidt echo have established connections between phase recovery, dynamical reversibility, and fidelity~\cite{PastawskiLevsteinUsaj1995,JalabertPastawski2001,Gorin2006,ZangaraPastawski2017}.

The angular dynamics of two-dimensional Fermi liquids has received particular attention following theoretical predictions of a hierarchy of relaxation times for different angular harmonics~\cite{Ledwith2019Tomographic,Ledwith2019Hierarchy}. The influence of long-lived angular modes on nonlinear thermoelectric response~\cite{HofmannRostami2024} and recent measurements of their relaxation rates using high-order cyclotron resonance in graphene~\cite{Moiseenko2025} motivate the development of spectroscopic probes of these degrees of freedom. Experiments on terahertz nonlinear spectroscopy in semiconductor quantum wells and correlated metals~\cite{Kuehn2011,Barbalas2025}, together with techniques for exciting and detecting plasmons at finite wave vectors~\cite{Wu2015,Ni2016,BarconsRuiz2023}, provide an experimental context for the study of electronic echoes.

From a theoretical perspective, Landau theory of Fermi liquids~\cite{Landau1956,Landau1957} describes the low-energy dynamics in terms of deformations of the Fermi surface. The quadratic bosonic action obtained in multidimensional bosonization~\cite{Haldane1994,HoughtonMarston1993,CastroNetoFradkin1994} describes the Fermi-liquid fixed point in the renormalization-group sense~\cite{CastroNeto1995}. Extensions beyond the quadratic approximation have addressed the nonlinear terms generated by the curvature of the fermionic dispersion and their role in Fermi-surface instabilities~\cite{KopietzHermissonSchonhammer1995,Khveshchenko1995,BarciOxman2003,Lawler2006}. Moreover, the formulation of nonlinear bosonization in terms of coadjoint orbits~\cite{Delacretaz2022} organizes the nonlinear dynamics and observables within a common effective theory.

In this work, we study electronic echoes in a two-dimensional Fermi liquid with isotropic density-density interactions. Our aim is to understand how the information stored in the angular deformation of the Fermi surface can be recovered through the nonlinear density response. We consider two spatially modulated pulses separated in time. The first pulse generates a deformation of the Fermi surface that evolves through phase mixing. The second pulse induces a partial reconstruction of this deformation, giving rise to an echo in the density response at a later time.

Using nonlinear bosonization, we calculate the second-order density response in terms of a retarded three-point susceptibility. We show that the interacting susceptibility can be expressed in terms of the free three-point susceptibility and three linear dielectric functions. From this result, we compute the time dependence of the density echo. We also introduce an angular fidelity to quantify the reconstruction of the Fermi-surface deformation and calculate its dependence on the Landau interaction parameter.

For repulsive interactions, we identify two contributions to the nonlinear density response: the echo associated with the particle-hole continuum and a resonance associated with zero sound. The excitation of zero sound also affects the reconstruction of the angular deformation, producing oscillations of the fidelity as a function of the time separation between the pulses. By splitting each excitation pulse into a pair of pulses, we show how the collective contribution can be suppressed, allowing us to resolve the continuum echo and control the reconstruction of the angular deformation.

The paper is organized as follows. Section~\ref{sec:model} introduces the model, the echo protocol, and the storage of phase information in angular harmonics. In Sec.~\ref{sec:response}, we develop the bosonized theory and calculate the second-order density response. Section~\ref{sec:echo} presents the free electronic echo and the angular fidelity. In Sec.~\ref{sec:interacting}, we analyze the interacting liquid and the control of memory retrieval through pulse shaping. Section~\ref{sec:experimental_perspectives} discusses the experimental scales and possible physical realizations. We conclude, in Section~\ref{sec:Discussion}, with a discussion of the implications for nonlinear Fermi-liquid spectroscopy. The details of the calculations are presented in the Appendices.

\section{Physical setup and echo kinematics}
\label{sec:model}

In this section, we introduce the Fermi liquid model and describe the physical mechanism underlying electronic echoes. We first analyze how phase mixing redistributes a deformation of the Fermi surface among its angular harmonics. We then introduce a two-pulse protocol and establish the conditions
under which the accumulated phases refocus, giving rise to an echo in the density response.

\subsection{A simple model}
We consider an isotropic two-dimensional Fermi liquid at zero temperature in the collisionless regime.

The Hamiltonian can be written as
\begin{equation}
H= H_0+H_{\rm int}+H_{\rm ext}.
\label{eq:H}
\end{equation}
The free part is given by
\begin{equation}
H_0=\int \dd^2x\;\psi^\dagger(x)\epsilon(-\ii\bm\nabla)\psi(x),
\label{eq:H0}
\end{equation}
where $\psi(x)$ is the fermionic field operator for a single species and
$x=(\bm x,t)$. We take a circular Fermi surface and a parabolic dispersion. The quasiparticle dispersion measured from the chemical potential is
\begin{equation}
 \xi_{\bm k}=\epsilon_{\bm k}-\mu=\frac{k^2}{2m}-\mu.
\end{equation}
Here $\bm k$ is the fermion momentum and $k=|\bm k|$.
In this simple model, the Fermi momentum is
$k_F=\sqrt{2m\mu}$, the Fermi velocity is $v_F=k_F/m$,
and the density of states is $\nu_F=k_F/(2\pi v_F)$.
Throughout this paper, we work in the long-wavelength
regime, $|\bm q|/k_F\ll 1$, where $\bm q$ is the
wave vector of the Fermi-surface deformation.

We define the local density fluctuation operator as
\begin{equation}
    \delta\rho(x) = :\psi^\dagger(x)\psi(x):
    \label{eq:deltarho}
\end{equation}
where $ :\psi^\dagger(x)\psi(x):=\psi^\dagger(x)\psi(x)-\langle FS|\psi^\dagger(x)\psi(x)|FS\rangle$
is the normal-ordered product with respect to the reference state $|FS\rangle$.

We consider the simplest isotropic effective interaction,
\begin{equation}
 H_{\rm int}=\frac{f_0}{2}\int \dd^2x\,(\delta\rho(x))^2.
 \label{eq:Hint}
\end{equation}
Here $F_0=\nu_F f_0>-1$ is the dimensionless Landau parameter.

An external time-dependent scalar potential $U(x)$ couples to the density,
\begin{equation}
 H_{\rm ext}=\int \dd^2x\,U(\bm x,t)\delta\rho(\bm x,t).
\end{equation}

\subsection{Phase mixing and Fermi-surface memory}

Let $\delta k(\theta,\bm x,t)$ denote the radial displacement of the
Fermi surface. For the parabolic dispersion, it is convenient to
describe the deformation by
\begin{align}
 u(\theta,\bm x,t)&=\frac{[k_F+\delta k(\theta,\bm x,t)]^2-k_F^2}{2m},
 \label{eq:area}
\end{align}
In terms of this deformation, the density fluctuation is
\begin{equation}
 \delta\rho(\bm x,t)=\nu_F\av{u(\theta,\bm x,t)}.
 \label{eq:mean-u}
\end{equation}

Here $\av{\cdots}=\int_0^{2\pi}\dd\theta\,(\cdots)/(2\pi)$.
For the collinear protocol considered here, we choose the $x$ axis
along the spatial modulations and write $\bm q=q\hat{\bm x}$, with
$q=\bm q\cdot\hat{\bm x}$ and $|\bm q|=|q|$.
Our Fourier convention is $e^{\ii(\bm q\cdot\bm x-\omega t)}
=e^{\ii(qx-\omega t)}$.
The linear collisionless Landau equation for the deformation is
\begin{equation}
 \partial_t u+v_F\cos\theta\,\partial_x
 (u+F_0\av{u}+U)=0.
 \label{eq:linear_u}
\end{equation}
For a Fourier component $q$, we decompose the deformation into angular harmonics,
\begin{align}
 u(\theta,q,t)&=\sum_{\ell}u_\ell(q,t)e^{\ii\ell\theta}\; .
 \label{eq:angular_memory}
\end{align}
Equations~\eqref{eq:mean-u} and \eqref{eq:angular_memory} relate
 the density to the isotropic component of the deformation,
\begin{equation}
 \delta\rho(q,t)=\nu_F u_0(q,t).
 \label{eq:density_u0}
\end{equation}
We consider the free evolution after a single instantaneous pulse $U\left(x,t\right) = B\left(x\right) \, \delta\left(t\right)$. For $F_0=0$, Eq.~\eqref{eq:linear_u} projected in angular harmonics gives
\begin{equation}
 \partial_t u_\ell=-\frac{\ii v_Fq}{2}
 \left[ u_{\ell-1}+u_{\ell+1} +  B \left( \delta_{\ell,1} + \delta_{\ell,-1} \right) \delta\left(t\right) \right],
 \label{eq:harmonic_diff_eq}
\end{equation}
where $B = B\left(q\right)$. We can separate the dynamics in two stages. First, considering an initially unperturbed Fermi surfaced, at $t=0^+$, the pulse excites the dipolar harmonics $\ell=\pm1$ through the initial condition
\begin{equation}
	u_\ell \left( q,0^+ \right) = - \frac{\ii v_Fq B}{2} \left( \delta_{\ell,1} + \delta_{\ell,-1} \right).
	\label{eq:initial_condition}
\end{equation}
For $t>0$, the external perturbation vanishes, and the coupling between neighboring harmonics redistributes the initial dipolar deformation among angular harmonics of different orders, including the isotropic component, according to
\begin{equation}
	\partial_t u_\ell=-\frac{\ii v_Fq}{2}
	\left(u_{\ell-1}+u_{\ell+1}\right),
	\label{eq:angular_chain}
\end{equation}
with subsequent evolution given by 
\begin{equation}
 u(\theta,q,t)=-\ii v_FqB\cos\theta\,
 e^{-\ii v_Fqt\cos\theta}.
 \label{eq:first_pulse}
\end{equation}
The angular harmonics of the deformation can be
expressed in terms of Bessel functions,
\begin{equation}
 u_\ell(q,t)=v_FqB(-\ii)^\ell J_\ell'(v_Fqt),
 \label{eq:angular_bessel}
\end{equation}
where $J_\ell$ is the Bessel function of the first kind
and the prime denotes differentiation with respect to
its argument. Therefore, the density response
\begin{equation}
 \delta\rho(q,t)=-\nu_F v_FqB J_1(v_Fqt),
 \label{eq:first_density}
\end{equation}
initially develops from the dipolar deformation and subsequently exhibits oscillations with an algebraically decaying envelope. This decay results from phase mixing, as different patches of the Fermi surface accumulate different dynamical phases. However, no information is lost, since the total angular harmonic weight is conserved
\begin{equation}
	\frac{d}{dt} \sum_{\ell} \left| u_\ell \left(q,t\right)\right|^2 = 0.
	\label{eq: harmonic_conservation}
\end{equation}
where we use Eq.~\eqref{eq:angular_bessel} together with the Bessel function orthogonality. By solving Eq.~\eqref{eq: harmonic_conservation} using the initial condition Eq.~\eqref{eq:initial_condition}, we can see that the norm of the deformation remains constant,
\begin{equation}
 \sum_\ell |u_\ell|^2=\frac{v_F^2q^2|B|^2}{2},
\end{equation}
and its spreading in angular-momentum space is quantified by
\begin{equation}
 \frac{\sum_\ell \ell^2|u_\ell|^2}
 {\sum_\ell |u_\ell|^2}
 =1+\frac{(v_Fqt)^2}{4},
 \label{eq:angular_spread}
\end{equation}
which follows directly from the orthogonality of the angular harmonics. At long times, the angular distribution extends to $|\ell|\sim v_F|q|t$.
The free evolution of a Fermi liquid can thus be understood as a transfer of amplitude between angular momentum modes of the Fermi-surface deformation. The amplitudes and relative phases of these harmonics retain information about the first pulse. In Section \ref{sec:echo} we depict in panels (a) and (b) of Figure \ref{fig:free} the first pulse density Eq.~\eqref{eq:first_density} and the angular weights of Eq.~\eqref{eq:angular_bessel} when we discuss about the whole two-pulse induced echo.

\subsection{Two-pulse protocol and phase refocusing}

Consider two spatially modulated pulses centered at $0$ and
$\tau$,
\begin{equation}
 U(x,t)=2B_1 f_1(t)\cos(q_1x)
       +2B_2 f_2(t-\tau)\cos(q_2x),
 \label{eq:pulse}
\end{equation}
where the modulation vectors are $\bm q_i=q_i\hat{\bm x}$ with
$q_2>q_1>0$, the envelopes $f_i$ are normalized to unit integral over time
and $B_i$ are the pulse strength. We select the Fourier
components $-\bm q_1$ and $+\bm q_2$, whose nonlinear mixing generates
a density modulation at $\bm q=\bm q_2-\bm q_1=q\hat{\bm x}$,
with $q=q_2-q_1>0$.

For weak perturbations, the expectation value of the density can be expanded in powers of $U$,
\begin{align}
 \langle\delta\rho(3)\rangle_U
 &=\int_1\chi^{(1)}(3;1)U(1)\nonumber\\
 &\quad+\frac{1}{2!}\int_1\int_2
 \chi^{(2)}(3;1,2)U(1)U(2)+O(U^3),
 \label{eq:response_expansion}
\end{align}
where $i=(\bm x_i,t_i)$, $\int_i=\int\dd t_i\,\dd^2x_i$, and
$\langle\delta\rho\rangle_U=\langle\rho\rangle_U-\rho_0$.
The retarded susceptibilities are defined by
\begin{equation}
 \chi^{(n)}(x;x_1,\ldots,x_n)=
 \left.\frac{\delta^n\langle\delta\rho(x)\rangle_U}
 {\delta U(x_1)\cdots\delta U(x_n)}\right|_{U=0}.
 \label{eq:response_definition}
\end{equation}
Causality requires all input times to precede or coincide with the observation time.

We define the mixed density response to the two pulses $U_1$ and $U_2$ in Eq.~\eqref{eq:pulse} as
\begin{align}
 \delta\rho_{12}(3)
 &=\delta\rho[U_1+U_2](3)-\delta\rho[U_1](3)
 \nonumber\\
 &\quad-\delta\rho[U_2](3)\nonumber\\
 &=\int_1\int_2\chi^{(2)}(3;1,2)U_1(1)U_2(2)
 \nonumber\\
 &\quad+O(U^3).
 \label{eq:mixed_response}
\end{align}
Here $\delta\rho[U]$ is the density change induced by
the source $U$. The symmetry of the two input arguments cancels
the factor $1/2!$ in Eq.~\eqref{eq:response_expansion}.
The leading mixed response, proportional to $B_1B_2$, measures
the influence of the first-pulse deformation on the response
to the second. In analogy with Eq.~\eqref{eq:mean-u}, we can write this mixed density response in terms of the deformation
\begin{equation}
	\delta \rho_{12} \left(q,t\right) = \nu_F\, u_{12;\ell=0} \left(q,t\right). 
	\label{eq:mixed_density_deformation}
\end{equation}
here we call the coefficient $u_{12,\ell=0}$ the isotropic component of the mixed Fermi-surface deformation induced by the two pulses. This definition will prove useful later.

For instantaneous pulses in the free limit,  the deformation generated by the first pulse at $-q_1$ acquires a phase factor $e^{\ii v_Fq_1\tau\cos\theta}$ by the time of the 
second pulse. Nonlinear mixing transfers this angular phase pattern to the Fourier component $q$, which subsequently evolves with the phase factor   $e^{-\ii v_Fq(t-\tau)\cos\theta}$. The resulting phase factor is
\begin{gather}
 e^{\ii v_Fq_1\tau\cos\theta}
 e^{-\ii v_Fq(t-\tau)\cos\theta}
 =e^{-\ii\xi\cos\theta}
 \label{eq:refocus}
\end{gather}
with $  \xi=v_Fq(t-t_e)$ and 
\begin{equation}
 t_e=\frac{q_2\tau}{q_2-q_1}.
 \label{eq:te}
\end{equation}
The accumulated phases refocus simultaneously on the entire Fermi surface
 at $t=t_e>\tau$ ($\xi=0$).
The change from $-\bm q_1$ to $\bm q$ reverses the sign of the phase evolution
in Eq.~\eqref{eq:angular_chain}.
High angular harmonics in the mixed channel recombine
into low harmonics as $t$ approaches $t_e$.
The recovery of the isotropic component gives rise to the density echo, as we will show in Section \ref{sec:echo}.
To determine the reconstructed deformation and the corresponding
density response, Eq.~\eqref{eq:mixed_response}, we develop the nonlinear
bosonization formalism in the next section.

\section{Nonlinear bosonization and three-point response}
\label{sec:response}
In this section, we use nonlinear bosonization to calculate
the second-order density response of the Fermi liquid.
We first express the density operator and the action in terms
of the bosonic field, and then derive the linear and nonlinear
density susceptibilities.

\subsection{Bosonic action}
Coherent deformations of the Fermi surface can be parametrized by a bosonic field $\phi(\bm x,\theta,t)$. The unit vectors $\bm n=(\cos\theta,\sin\theta)$ and $\bm t=(-\sin\theta,\cos\theta)$ are normal and tangent to the Fermi surface at a Fermi point labelled by the angle $\theta$. It is useful to introduce the normal and tangential directional derivatives
\begin{align}
 \nabla_n&=\bm n\cdot\bm\nabla,
 \label{eq:nablan} \\
 \nabla_t&=\bm t\cdot\bm\nabla .
 \label{eq:nablat}
\end{align}

The density operator $\delta\rho$ can be expressed in terms of the bosonic field $\phi$. Expanding in powers of $\phi$, we obtain
\begin{equation}
\delta\rho=\rho_1[\phi]+\rho_2[\phi]+O(\phi^3),
\end{equation}
where $\rho_1$ is the linear component of the density, obtained in linear bosonization~\cite{CastroNetoFradkin1994},
\begin{equation}
\rho_1=\nu_F v_F\av{\nabla_n\phi}.
\label{eq:rho1}
\end{equation}
Comparing with Eq. (\ref{eq:mean-u}), we find that to   linear order, the deformation of Eq.~\eqref{eq:area} is 
 \begin{equation}
u(\theta, {\bf x}, t)=v_F\nabla_n\phi.
\end{equation}

The second-order contribution to the density follows from the coadjoint orbit construction~\cite{Delacretaz2022} and is given by
\begin{align}
 \rho_2&=\frac{\nu_F v_F}{2k_F}
 \av{\nabla_t(\nabla_n\phi\,\partial_\theta\phi)}.
 \label{eq:density}
\end{align}
The same construction determines the bosonic action (see
Appendix~\ref{app:orbit}). Expanding in powers of $\phi$
and treating the external potential $U$ as being of the same
order as $\phi$, we obtain
\begin{equation}
S[\phi]= S_2[\phi]+ S_3[\phi]+ O(\phi^4).
\end{equation}
The quadratic contribution,
\begin{align}
S_2={}&-\int_{t,\bm x}\left\{
 \frac{\nu_F v_F}{2}\av{\nabla_n\phi\,\partial_t\phi+v_F(\nabla_n\phi)^2}
 \right.\nonumber\\
 &\left.\quad+\frac{f_0}{2}\rho_1^2+U\rho_1\right\},
 \label{eq:action2}
\end{align}
coincides with the one obtained from linear bosonization~\cite{CastroNetoFradkin1994, BarciOxman2003, Lawler2006}.
At this order, only normal spatial derivatives of the bosonic field appear. We use the notation $\int_{t,\bm x}=\int\dd t\,\dd^2x$.

The cubic correction to the effective action is
\begin{align}
  S_3={}&-\int_{t,\bm x}\left\{
 \frac{\nu_F v_F}{6k_F}
 \av{\nabla_n\phi(\nabla_t\phi\,\partial_t\partial_\theta\phi
       -\partial_t\nabla_t\phi\,\partial_\theta\phi)}\right.\nonumber\\
&\left.\quad +\frac{\nu_F v_F^2}{4k_F}\av{(\nabla_n\phi)^3}
 +f_0\rho_1\rho_2+U\rho_2\right\}.
 \label{eq:action3}
\end{align}
The first term of $S_3$ follows from the
Wess--Zumino--Witten (WZW) term of nonlinear bosonization~\cite{Delacretaz2022},
and the second from the parabolic band Hamiltonian~\cite{BarciOxman2003}.
The remaining two terms arise from the quadratic
contribution to the density in the interaction and
in the coupling to the external potential. In these terms, $\rho_1$ and $\rho_2$ are given by Eqs. (\ref{eq:rho1}) and (\ref{eq:density}) respectively. 
The cubic terms originating from the free part of the action
contain an additional spatial derivative and a factor of $1/k_F$
relative to the quadratic terms. Together with $\rho_2$, they give
the leading nonlinear corrections in the long-wavelength regime,
already present in the free Fermi gas.

\subsection{Linear response}

We calculate the density response in the saddle-point
approximation to the bosonic action. We first determine
the bosonic propagator and the linear density susceptibility
from the quadratic action $S_2$ and the linear contribution
to the density $\rho_1[\phi]$.

For modes with nonzero normal momentum, the stationary
condition $\delta S_2/\delta\phi=0$ yields the linear
equation of motion for the bosonic field,
\begin{equation}
 \left(\partial_t+v_F\nabla_n\right)\phi
 +f_0\rho_1=-U.
 \label{eq:linear_eom}
\end{equation}
Acting with $v_F\nabla_n$ on both sides of this equation
gives Eq.~\eqref{eq:linear_u}. Therefore, the saddle point equation for the bosonic field $\phi$, corresponds with the collitionless Landau equation for the deformation. 

For a Fourier component with wave vector $\bm q=q\hat{\bm x}$,
we define
\begin{equation}
 D_\theta=\omega+\ii0^+-v_Fq_\theta,
 \label{eq:Dtheta}
\end{equation}
where $q_\theta=\bm n(\theta)\cdot\bm q=q\cos\theta$
is the normal component of the wave vector.
From the quadratic action in Fourier space, we obtain
the inverse retarded propagator,
\begin{align}
 [G^R_\phi(\theta,\theta')]^{-1}(q,\omega)
 &=\nu_F v_F q_\theta D_\theta\,
 \delta_{\theta\theta'}
 -f_0(\nu_F v_F)^2 q_\theta q_{\theta'},
\end{align}
where $\delta_{\theta\theta'}$ is the angular delta function
normalized with the measure $\dd\theta'/(2\pi)$.
Hereafter, we suppress the momentum and frequency arguments
of the propagator when there is no ambiguity.

The saddle-point field in the presence of the external
potential is given by
\begin{equation}
 \phi_{\rm sp}(q,\omega,\theta)=-\ii\nu_F v_F U(q,\omega)
 \int\frac{\dd\theta'}{2\pi}\,
 G_\phi^R(\theta,\theta') q_{\theta'}.
\end{equation}
Since the linear density is
$\rho_1=\nu_F v_F\av{\nabla_n\phi}$,
the linear density susceptibility is
\begin{align}
 \chi^{(1)}(q,\omega)
 &= (\nu_F v_F)^2
 \int\frac{\dd\theta\,\dd\theta'}{(2\pi)^2}\,
 q_\theta G_\phi^R(\theta,\theta') q_{\theta'}.
\end{align}
The factors $q_\theta$ and $q_{\theta'}$ in this expression
cancel the singularity of the free bosonic propagator
at zero normal momentum.

Since the interaction couples only to the angular average of
the deformation, the quadratic kernel can be inverted explicitly:
\begin{align}
 G_\phi^R(\theta,\theta')
 &=\frac{\delta_{\theta\theta'}}
 {\nu_F v_F q_\theta D_\theta}
 +\frac{f_0}
 {D_\theta D_{\theta'}\varepsilon(q,\omega)},
\end{align}
where
\begin{equation}
 \varepsilon(q,\omega)=1-f_0\chi_0(s)
\end{equation}
is the dielectric function, and
\begin{equation}
 \chi_0(s)=\nu_F v_F\av{q_\theta/D_\theta}
\end{equation}
is the free density susceptibility, where we have defined the dimensionless frequency
$s=(\omega+\ii0^+)/(v_Fq)$.

The contraction of the propagator entering the
saddle-point solution is
\begin{equation}
 \nu_F v_F\int\frac{\dd\theta'}{2\pi}\,
 G_\phi^R(\theta,\theta')q_{\theta'}
 =\frac{1}{D_\theta\varepsilon(q,\omega)}.
\end{equation}
Thus, the linear displacement of the Fermi surface
induced by the external potential is
\begin{equation}
 \nabla_n\phi_{\rm sp}(q,\omega,\theta)=
 \frac{q\cos\theta}{\omega+\ii0^+-v_Fq\cos\theta}\,
 \frac{U(q,\omega)}{\varepsilon(q,\omega)}.
 \label{eq:a}
\end{equation}
Averaging over the Fermi surface, we obtain
\begin{equation}
 \langle\delta\rho(q,\omega)\rangle_U
 =\chi^{(1)}(q,\omega)U(q,\omega)+O(U^2),
\end{equation}
where
\begin{equation}
 \chi^{(1)}(q,\omega)
 =\frac{\chi_0(s)}{\varepsilon(q,\omega)}.
 \label{eq:linear}
\end{equation}
The angular integration in the free density susceptibility
gives
\begin{equation}
 \chi_0(s)=\nu_F\left(\frac{s}{\sqrt{s^2-1}}-1\right).
\end{equation}
The square root is analytic in the complex plane cut along
$[-1,1]$ and approaches $s$ at infinity. The retarded
prescription approaches the real $s$ axis from above
for $q>0$ and from below for $q<0$.

The particle-hole continuum occupies $|s|<1$.
For $F_0>0$, the response also has zero-sound poles
at $\omega=\pm v_F|q|s_0$, where
\begin{equation}
 s_0=\frac{1+F_0}{\sqrt{1+2F_0}}.
 \label{eq:s0}
\end{equation}
For $-1<F_0\leq 0$, the spectral weight of the density
response is entirely distributed within the particle-hole
continuum.

\subsection{Free nonlinear susceptibility}

We first calculate the second-order density susceptibility
of the free Fermi gas ($F_0=0$), for which both the cubic
bosonic action and the quadratic density operator contribute
to the response. The susceptibility defined in
Eq.~\eqref{eq:response_definition} can be expressed as
a retarded three-point density correlation function,
\begin{align}
 \chi^{(2)}(3;1,2)
 &=(-\ii)^2\Theta(t_3-t_1)\Theta(t_1-t_2)
 \nonumber\\
 &\quad\times
 \langle[[\hat\rho(3),\hat\rho(1)],\hat\rho(2)]\rangle
 +(1\leftrightarrow2),
 \label{eq:kubo}
\end{align}
where the expectation value is taken in equilibrium.

Within the saddle-point approximation, the second-order
density response follows from the third-order contribution
to the generating functional. To obtain this contribution,
it is sufficient to evaluate $S_3$, including its coupling
to the external potential through $\rho_2$, on the linear
solution derived in the previous subsection. The second-order
correction to the saddle-point field does not contribute at
this order because $S_2$ is stationary at the linear solution.
The implementation of the retarded response on the closed-time
contour is described in Appendix~\ref{app:diagrams}.

We work in Fourier space and denote the two input
momenta and frequencies by $Q_i=(q_i,\omega_i)$,
with $i=1,2$, and the output by
$Q=Q_1+Q_2=(q,\omega)$.
We define
\begin{equation}
 D(Q,\theta)=\omega-v_Fq\cos\theta.
\end{equation}
The retarded prescription is implemented by assigning
positive imaginary parts to $\omega_1$ and $\omega_2$,
with $\omega=\omega_1+\omega_2$.
From the linear solution at $F_0=0$, we have
\begin{equation}
 \phi_{\rm sp}(Q,\theta)=-\frac{\ii U(Q)}{D(Q,\theta)}.
\end{equation}

There are three contributions to the free nonlinear
susceptibility: the cubic term in the band energy,
the cubic WZW term, and the quadratic contribution
to the density operator. The latter contributes at
each of the three density insertions. Denoting these
contributions by $\chi_H$, $\chi_W$, and $\chi_\rho$,
respectively, we write
\begin{equation}
 \chi_0^{(2)}=\chi_H+\chi_W+\chi_\rho.
\end{equation}

To combine the three contributions, we take all momenta
and frequencies as incoming, setting $Q_0=-Q$ and
$D_i=D(Q_i,\theta)$. Using
$\omega_i=D_i+v_Fq_i\cos\theta$, we obtain
\begin{align}
 \chi_0^{(2)}={}&
 \frac{\nu_F v_F^2 q_0q_1q_2}{k_F}
 \left\langle\frac{\cos\theta}{D_0D_1D_2}\right.
 \nonumber \\
 &\left.\quad+\frac{1}{2}\partial_\theta
 \left(\frac{\cos^2\theta\sin\theta}{D_0D_1D_2}\right)
 \right\rangle_\theta .
\end{align}
The total angular derivative integrates to zero by periodicity.
Since $q_0=-q$ and $D_0=-D(Q,\theta)$, the free nonlinear
susceptibility reduces to (suppressing the common angular
argument of the denominators)
\begin{equation}
 \chi_0^{(2)}(Q;Q_1,Q_2)=
 \frac{\nu_F v_F^2}{k_F}q_1q_2q
 \av{\frac{\cos\theta}{D(Q)D(Q_1)D(Q_2)}} .
 \label{eq:chi0}
\end{equation}
The angular integration in Eq.~\eqref{eq:chi0} can be performed
explicitly using partial fractions. In terms of the dimensionless
frequencies $s_i=\omega_i/(v_Fq_i)$ and $s=\omega/(v_Fq)$,
the result takes the compact form
\begin{align}
 \chi_0^{(2)}(Q;Q_1,Q_2)&=
 \frac{1}{v_Fk_F } \frac{q}{q_1q_2} \nonumber \\
&\times  \frac{q_1\chi_0(s_1)+q_2\chi_0(s_2)-q\chi_0(s)}
 {(s_1-s_2)^2}.
 \label{eq:chi0_explicit}
\end{align}
This structure also appears in previous calculations of the electron
gas using the random phase approximation~\cite{Bergara1999}.

Thus, the free nonlinear susceptibility is fully determined
by the free linear density response and the energy scale $v_Fk_F$.
This scale reflects the curvature of the parabolic
dispersion, while the frequency dependence originates from
the propagation of Fermi-surface deformations. 

The derivation of the three individual contributions is given
in Appendix~\ref{app:diagrams}.

\subsection{Interacting nonlinear susceptibility}

We now consider $F_0\ne 0$. As shown in the linear response calculation, the
interaction modifies the linear solution by a factor of
$\varepsilon^{-1}$ at the corresponding momentum and frequency.
The contributions from the cubic band and WZW terms therefore
acquire three inverse dielectric factors, one for each of
$Q$, $Q_1$, and $Q_2$.

The contributions from $\rho_2$ involve only two bosonic
fields and hence initially contain only two inverse dielectric
factors. For a quadratic density insertion with momentum and
frequency $P\in\{Q,Q_1,Q_2\}$, the cubic interaction term
$f_0\rho_1\rho_2$ in Eq.~\eqref{eq:action3} provides an
additional contribution. With the same causal prescription
as above, the sum of these two contributions introduces the
factor
\begin{equation}
 1+f_0\frac{\chi_0}{\varepsilon(P)}
 =\frac{1}{\varepsilon(P)} ,
\end{equation}
with $\chi_0$ evaluated at the momentum and frequency of the insertion.
Thus all contributions to the three-point function
acquire the same three inverse dielectric factors, and the
interacting susceptibility is
\begin{equation}
 \chi^{(2)}(Q;Q_1,Q_2)=
 \frac{\chi_0^{(2)}(Q;Q_1,Q_2)}
 {\varepsilon(Q)\varepsilon(Q_1)\varepsilon(Q_2)} .
 \label{eq:chi2}
\end{equation}

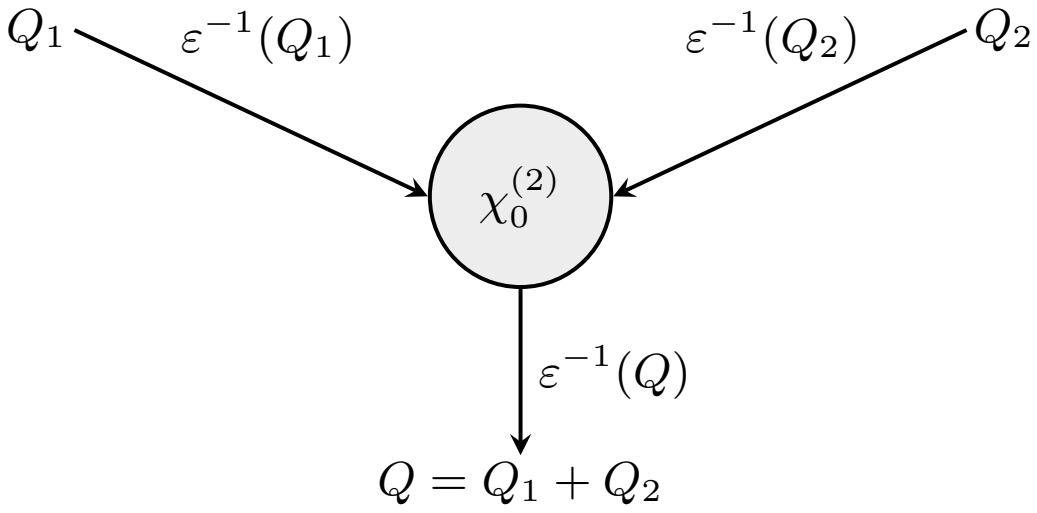
\begin{figure}[t]
 \centering
 \begin{tikzpicture}[x=1cm,y=1cm,>=stealth,
   font=\small,line width=0.75pt]
  \node[inner sep=1pt] (in1) at (0.25,2.20) {$Q_1$};
  \node[inner sep=1pt] (in2) at (6.65,2.20) {$Q_2$};
  \node[draw,circle,minimum size=1.20cm,
    inner sep=2pt,fill=black!7] (v) at (3.45,1.10) {$\chi_0^{(2)}$};
  \node[inner sep=1pt] (out) at (3.45,-0.80) {$Q=Q_1+Q_2$};
  \draw[->] (in1.east) -- (v.west);
  \draw[->] (in2.west) -- (v.east);
  \node[inner sep=1pt] at (1.78,2.15) {$\varepsilon^{-1}(Q_1)$};
  \node[inner sep=1pt] at (5.12,2.15) {$\varepsilon^{-1}(Q_2)$};
  \draw[->] (v.south) -- (out.north)
    node[midway,right,inner sep=3pt] {$\varepsilon^{-1}(Q)$};
 \end{tikzpicture}
 \caption{Factorization of the interacting second-order density
 susceptibility, Eq.~\eqref{eq:chi2}. The two input fluctuations
 carry $Q_1$ and $Q_2$, and the output carries $Q=Q_1+Q_2$.
 Each line denotes the indicated inverse dielectric factor.
 The central object represents the full free nonlinear susceptibility. The arrows indicate
 the physical direction of the causal response.}
 \label{fig:chi2_dressing}
\end{figure}

The factorization in Eq.~\eqref{eq:chi2}, illustrated in
Fig.~\ref{fig:chi2_dressing}, separates the nonlinear coupling,
described by the free susceptibility, from the effect of
interactions on the propagation of the incoming and outgoing
fluctuations. At this order, the three dielectric factors contain the
interaction dependence for the quadratic density interaction
considered here, modifying the particle-hole continuum
and introducing zero-sound poles for $F_0>0$.

The susceptibility is symmetric under exchange of the two
inputs and vanishes for a spatially uniform input or output
at nonzero causal frequencies.

Equations~\eqref{eq:chi0} and \eqref{eq:chi2} determine
the second-order density response to weak collinear
perturbations in the long-wavelength, collisionless regime.
In the following section, we use these susceptibilities to
calculate the density echo generated by the two-pulse protocol.

\section{Free electronic echo and angular fidelity}
\label{sec:echo}

We first consider the free Fermi gas and calculate the density
response to the two-pulse protocol. We then analyze the
reconstruction of the Fermi-surface deformation and quantify
it in terms of an angular fidelity.

\begin{figure*}[t]
 \includegraphics[width=0.80\textwidth]{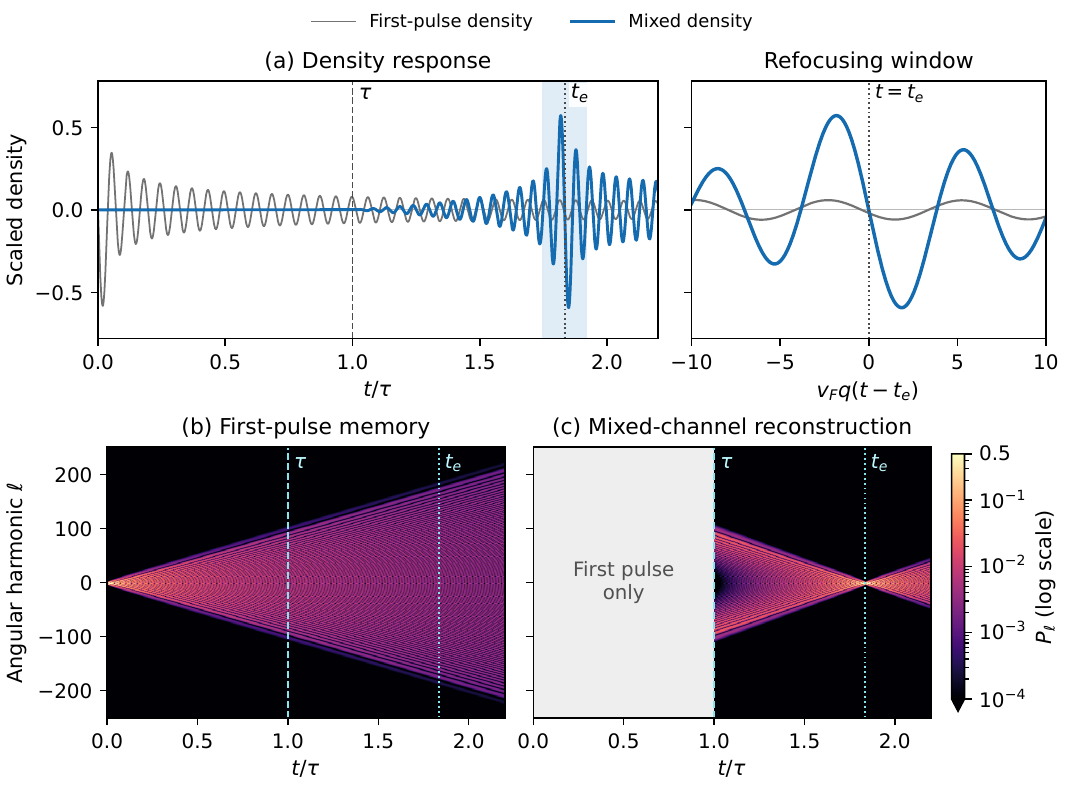}
 \caption{Free electronic echo for $F_0=0$, $q_2=2.2q_1$ and
 $v_Fq_1\tau=100$, with instantaneous pulses. Dashed and dotted
 vertical lines mark $\tau$ and $t_e$, respectively.
 (a) First-pulse density, Eq.~\eqref{eq:first_density} evaluated in the channel $-\bm q_1$,
 and mixed density, Eq.~\eqref{eq:freeecho}, normalized by
 $\nu_F v_F q_1 B_1$ and
 $(\nu_F q_1q_2 B_1B_2/m)v_Fq_1\tau$, respectively.
 The shaded time window is enlarged on the right.
 (b) Angular weights $P_\ell=|u_\ell|^2/\sum_j|u_j|^2$ of
 Eq.~\eqref{eq:angular_bessel} for the first pulse.
 (c) The same weights for Eq.~\eqref{eq:angular_echo}, using
 the Fourier decomposition in Eq.~\eqref{eq:angular_memory}.
 The color scale is logarithmic.}
 \label{fig:free}
\end{figure*}

The inverse Fourier transform of Eq.~\eqref{eq:chi0} for
instantaneous pulses with input momenta $-\bm q_1$ and $\bm q_2$ gives,
for $t>\tau$,
\begin{equation}
 \delta\rho_{12}^{(0)}(q,t)=
 -\frac{\nu_F v_F B_1B_2}{m}
 q_1q_2q(t-\tau)J_1(\xi).
 \label{eq:freeecho}
\end{equation}
The density response changes sign at $t=t_e$ and has a
characteristic width $(v_Fq)^{-1}$. At fixed $\xi$, its amplitude
grows linearly with the delay in the weak-pulse regime for
$v_Fq_1\tau\gg1$. For $|t-t_e|\ll t_e-\tau$, the prefactor
$t-\tau$ is approximately constant and the echo recovers the
Bessel profile of the single-pulse response, with wave vector
$\bm q$ and time origin $t_e$.

To understand the reconstruction of the Fermi-surface deformation,
we solve its nonlinear equation of motion in the free limit
(Appendix~\ref{app:orbit}). To order $B_1B_2$, we obtain
\begin{align}
 u_{12}^{(0)}(\theta,q,t)
 &=\frac{q_1q_2B_1B_2}{m}e^{-\ii\xi\cos\theta}
 \big[\cos(2\theta)\nonumber\\
 &\quad-\ii\big(v_Fq_1\tau\cos\theta
              +\xi\cos^3\theta\big)\big].
 \label{eq:angular_echo}
\end{align}
This expression includes the nonlinear deformation induced by
the second pulse and its subsequent nonlinear evolution. Its angular average gives Eq.~\eqref{eq:freeecho} which recovers Eq.~\eqref{eq:mixed_density_deformation}. At $t=t_e$,
the phase factor becomes unity and only the angular harmonics
$\ell=\pm1,\pm2$ remain. The isotropic component vanishes at
this instant and develops on either side of $t_e$ as the phases
evolve. This explains the sign change in the density response.

The refocusing of the phases can be interpreted as an effective
time reversal, analogous to the Loschmidt
echo~\cite{Gorin2006,Goussev2012}. The free evolution of the
Fermi-surface deformation in Eq.~\eqref{eq:angular_chain} can be
written in the Schr\"odinger form $\ii\partial_t u=\mathcal H_q u$,
with $\mathcal H_q=v_Fq\cos\theta$. Since
$\mathcal H_q=-(q/q_1)\mathcal H_{-q_1}$, the evolution operators
before and after the second pulse satisfy
\begin{equation}
 e^{-\ii\mathcal H_q(t_e-\tau)}
 e^{-\ii\mathcal H_{-q_1}\tau}=\mathbb I.
 \label{eq:echo_reversal}
\end{equation}
For $q_2=2q_1$, the two generators differ only by a sign and
$t_e=2\tau$. The reversed phase evolution follows from the
change of wave vector, while the nonlinear dynamics
determines the angular weights in Eq.~\eqref{eq:angular_echo}.

At $t=t_e$, the reconstructed deformation contains both dipolar
and quadrupolar components. We quantify the reconstruction by
the angular fidelity, defined as the squared normalized overlap
of the initial deformation
$u_1(\theta,-q_1,0^+)$ and the mixed deformation
$u_{12}^{(0)}(\theta,q,t)$ for $t>\tau$:
\begin{equation}
 \mathcal F_{\rm ang}(t)=
 \frac{\big|\av{u_1^*(0^+)u_{12}^{(0)}(t)}\big|^2}
 {\av{|u_1(0^+)|^2}\av{|u_{12}^{(0)}(t)|^2}} .
 \label{eq:angular_fidelity}
\end{equation}
The angular and wave-vector arguments are implicit. This
quantity compares the angular dependence of the deformations,
independently of their overall amplitudes and phases. At $t=t_e$, Eq.~\eqref{eq:angular_echo}
gives a superposition of $\cos(2\theta)$ and
$-\ii v_Fq_1\tau\cos\theta$, while the initial deformation
is proportional to $\cos\theta$. The orthogonality of the
two harmonics yields
\begin{equation}
 \mathcal F_{\rm ang}(t_e)=
 \frac{(v_Fq_1\tau)^2}{1+(v_Fq_1\tau)^2}.
 \label{eq:angular_fidelity_free}
\end{equation}
The angular fidelity approaches unity at large delay within
the weak-pulse regime, indicating recovery of the initial
angular profile up to an overall complex factor.

Figure~\ref{fig:free}~(a) shows the free echo in the density
response, with an enlarged view of the refocusing window. The first-pulse density is small at the time of the
second pulse. Panel (b) shows the spreading of the first-pulse deformation
over harmonics of order $|\ell|\sim v_Fq_1\tau$, while panel (c)
shows their reconstruction into the harmonics $\ell=\pm1,\pm2$
at $t=t_e$. With the parameters in this figure, $ \mathcal F_{\rm ang}(t_e)=0.9999$.

\section{Interacting echoes: memory, fidelity, and control}
\label{sec:interacting}

We now consider the effect of interactions on the density echo
and on the reconstruction of the Fermi-surface deformation.
We then show how the excitation of zero sound can be controlled
by modifying the temporal profile of the pulses.

\subsection{Continuum memory and collective resonance}

As discussed in Sec.~III.B, the excitation spectrum of the Fermi
liquid consists of a particle-hole continuum and, for repulsive
interactions, two zero-sound modes. We now analyze how these
excitations contribute to the second-order density response.

To express the nonlinear susceptibility, Eq.~\eqref{eq:chi2},
in the time domain, we introduce the retarded function
\begin{equation}
 g_q(\theta,t)=\int\frac{\dd\omega}{2\pi}
 \frac{e^{-\ii\omega t}}
 {D(q,\omega,\theta)\varepsilon(q,\omega)}.
 \label{eq:g}
\end{equation}
This function describes the linear evolution of the Fermi-surface
deformation in the presence of interactions. In the free limit,
$g_q(\theta,t)=-\ii e^{-\ii v_Fqt\cos\theta}$ for $t>0$.

For $t>\tau$, we normalize the mixed density response by the
prefactor of the free echo in Eq.~\eqref{eq:freeecho},
\begin{equation}
 \mathcal R(t)=
 \frac{\delta\rho_{12}(q,t)}
 {-\nu_F B_1B_2(v_F/m)q_1q_2q(t-\tau)}.
 \label{eq:norm}
\end{equation}
The inverse Fourier transform of Eq.~\eqref{eq:chi2}
then yields
\begin{align}
 \mathcal R(t)&=\frac{1}{t-\tau}
 \int_0^{t-\tau}\dd t'
 \nonumber\\
 &\quad\times\av{\cos\theta\,g_{-q_1}(t-t')
 g_{q_2}(t-\tau-t')g_q(t')}.
 \label{eq:time}
\end{align}
The three retarded functions correspond to the wave vectors
of the two input components, $-q_1$ and $q_2$, and of the output,
$q=q_2-q_1$. Their common angular argument is implicit.
For $F_0=0$, we recover $\mathcal R(t)=J_1(\xi)$.

At large times the evolution is determined by the spectrum of
$g_q$. In the continuum, the frequency at each angle is
$\omega=v_Fq\cos\theta$. The interaction modifies the amplitude
through the inverse dielectric function evaluated at this
frequency. For positive and negative $q$, the corresponding
amplitudes are $A_+$ and $A_-$, respectively,
\begin{align}
 A_\pm(\theta)&=
 \frac{1}
 {1+F_0\pm\ii F_0\cos\theta/|\sin\theta|}.
\label{eq:weights}
\end{align}

For $F_0>0$, the retarded function Eq.~\eqref{eq:g} also contains contributions
from the zero-sound poles at $\omega=\eta v_Fqs_0$, with
$\eta=\pm1$ and $s_0$ defined by Eq.~\eqref{eq:s0}. Their residues are
\begin{equation}
 C_\eta(\theta)=
 \frac{\eta F_0^2}
 {(1+2F_0)^{3/2}(\eta s_0-\cos\theta)}.
 \label{eq:collective_weights}
\end{equation}
The large-time form of the retarded function is then
\begin{align}
 g_q(\theta,t)={}&
 -\ii A_{\operatorname{sgn}(q)}(\theta)
 e^{-\ii v_Fqt\cos\theta}
 \nonumber\\
 &-\ii\sum_{\eta=\pm1}
 C_\eta(\theta)e^{-\ii v_Fq\eta s_0t}
 +O(t^{-1/2}),
 \label{eq:legs}
\end{align}
where the pole sum is present for $F_0>0$ and the remainder
comes from the continuous spectrum.

Substituting Eq.~\eqref{eq:legs} into Eq.~\eqref{eq:time}, we
obtain products of continuum and collective contributions.
For three continuum contributions, the frequencies
are proportional to $v_F\cos\theta$. Since $q=q_2-q_1$, the
dependence on the integration time cancels, leaving the phase
factor $e^{-\ii\xi\cos\theta}$ of Eq.~\eqref{eq:refocus}.
The same cancellation occurs for three zero-sound contributions
with a common value of $\eta$, yielding the phase
$e^{-\ii\eta s_0\xi}$. The other combinations have a nonzero frequency mismatch
for almost every angle, and their normalized contributions
vanish at large delay.
Thus, at fixed $\xi$ and $F_0$, we obtain
\begin{equation}
 \lim_{\tau\to\infty}\mathcal R(t)
 =\mathcal E(\xi)+\mathcal Z(\xi).
 \label{eq:limit}
\end{equation}

The continuum contribution is
\begin{equation}
 \mathcal E(\xi)=
 \ii\av{\cos\theta\,|A_+(\theta)|^2
 A_+(\theta)e^{-\ii\xi\cos\theta}}.
 \label{eq:E}
\end{equation}
The interference of the phases associated with the different
velocity components localizes the continuum response around
$t_e$. The interaction introduces an even component into the
odd response of the free gas, with $\mathcal E(0)$ positive for
repulsion and negative for attraction. At fixed $F_0$, the
response as a function of $\xi$ is independent of $q_2/q_1$.

The contribution from the resonant mixing of zero-sound modes
is obtained by averaging the corresponding products of residues,
\begin{equation}
 \mathcal Z(\xi)=
 \begin{cases}
 \displaystyle
 \frac{3F_0(1+F_0)}{(1+2F_0)^{5/2}}
 \sin(s_0\xi),&F_0>0,\\[2pt]
 0,&-1<F_0\leq0.
 \end{cases}
 \label{eq:Z}
\end{equation}
The zero-sound contribution exhibits persistent oscillations
with frequency $v_Fqs_0$. Both contributions are real and have
the same prefactor in Eq.~\eqref{eq:norm}.

\begin{figure*}
 \includegraphics[width=0.80\textwidth]
 {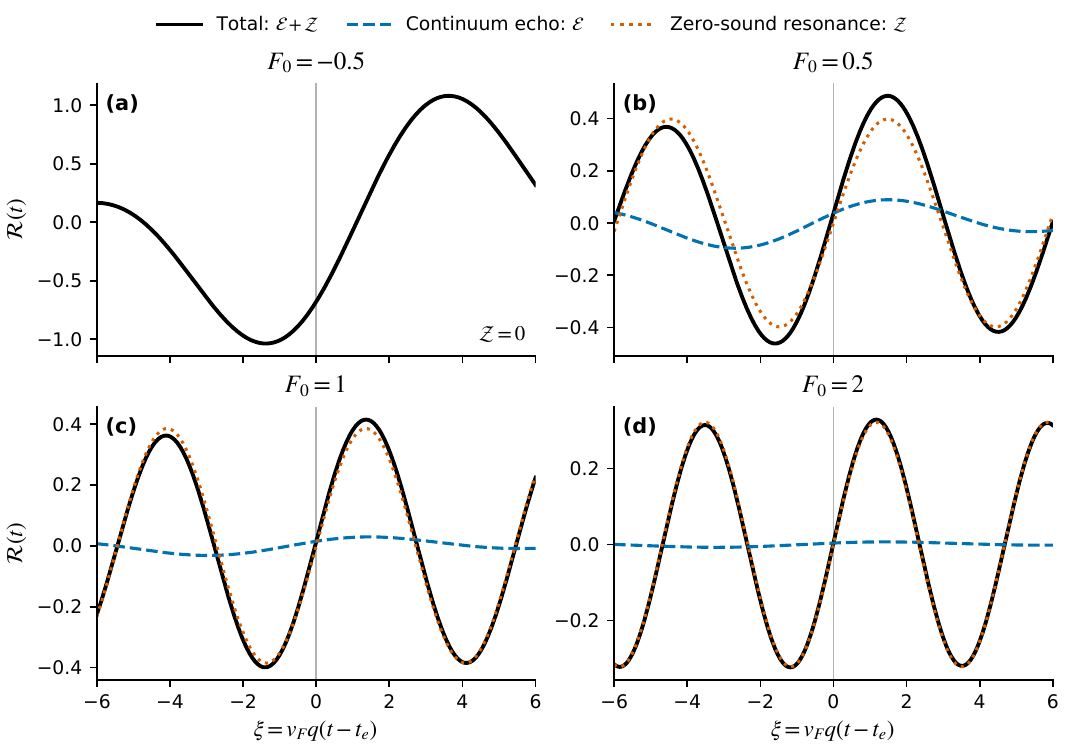}
\caption{Asymptotic normalized mixed density response
 $\mathcal R(t)$ for two instantaneous pulses, as a function of
 the scaled time $\xi=v_Fq(t-t_e)$, for (a) $F_0=-0.5$,
 (b) $F_0=0.5$, (c) $F_0=1$, and (d) $F_0=2$.
 The solid black line is the total response $\mathcal E+\mathcal Z$.
 The dashed blue and dotted orange lines represent the continuum echo
 [Eq.~\eqref{eq:E}] and the zero-sound resonance
 [Eq.~\eqref{eq:Z}], respectively. In (a), $\mathcal Z=0$,
 so only the total response is shown. The vertical gray line
 marks the refocusing time $t=t_e$.}
 \label{fig:asym}
\end{figure*}

Figure~\ref{fig:asym} shows the asymptotic response for
$F_0=-0.5,0.5,1,2$. For attractive interactions, only the
continuum contributes. For repulsive interactions, the collective
oscillations can dominate the density response near $t_e$.

\subsection{Collective modes and memory retrieval}

Zero sound affects both the preparation and the reconstruction
of the Fermi-surface deformation. For repulsive interactions,
the fraction of the energy deposited by the first pulse in the
continuum decreases with increasing $F_0$ (see
Appendix~\ref{app:fidelity}).

The zero-sound field excited by the second pulse
generates a residual deformation with fine angular
structure at $t=t_e$. At large pulse separations,
this deformation reduces the angular fidelity, while
its contribution to the density response is subleading.

We define the continuum fidelity using the angular overlap of
Eq.~\eqref{eq:angular_fidelity}, comparing the initial continuum
deformation with the outgoing continuum deformation generated
by its interaction with the response to the second pulse, including
the collective field.

For $-1<F_0\leq0$, the asymptotic continuum fidelity is
\begin{equation}
 \mathcal F_C(t_e)\simeq
 \frac{1+F_0}{1-2F_0(1+F_0)\mathcal E(0)^2},
 \label{eq:fidelity_attractive}
\end{equation}
For repulsive interactions ($F_0>0$), the inverse
fidelity is
\begin{align}
 \mathcal F_C(t_e)^{-1}
 &\simeq \frac{1+2F_0}{1+F_0}
 -2F_0(1+2F_0)^4\mathcal E(0)^2
 \nonumber\\
 &\quad+\left(\frac{q_2}{q}\right)^2
 \frac{F_0^4}{(1+F_0)(1+2F_0)^2}
 \nonumber\\
 &\quad\times\big[3+(5F_0+1)
 \cos^2(s_0v_Fq_1t_e)\big].
 \label{eq:fidelity_repulsive}
\end{align}
The first two terms describe the refocused continuum deformation.
The last term arises from the collective field excited by the
second pulse, reducing the fidelity and introducing oscillations
as a function of the pulse separation. The derivation of both
results is given in Appendix~\ref{app:fidelity}.

In the weak-interaction regime, $|F_0|\ll1$, the
asymptotic continuum fidelity reduces to
\begin{equation}
 \mathcal F_C(t_e)=1-|F_0|+O(F_0^2).
 \label{eq:fidelity_weak}
\end{equation}
For weak repulsion, the oscillatory contribution to the fidelity
due to zero sound is of order $F_0^4$.

As $F_0\to-1^+$, the energy cost of an isotropic
deformation of the Fermi surface vanishes as the system
approaches the Pomeranchuk instability. In this limit,
the continuum density response at the echo time behaves as
$\mathcal E(0)\simeq-1/[2(1+F_0)]$. From
Eq.~\eqref{eq:fidelity_attractive}, we obtain
\begin{equation}
 \mathcal F_C(t_e)\simeq 2(1+F_0)^2,
 \label{eq:fidelity_critical}
\end{equation}
The reconstructed deformation becomes dominated by its
isotropic component, reducing its overlap with the
initial dipolar deformation.

Both limiting behaviors can be seen in
Fig.~\ref{fig:fidelity}. The linear dependence on $|F_0|$
gives rise to the cusp at $F_0=0$, while the fidelity
vanishes quadratically as $F_0\to-1^+$.
For repulsive interactions, the zero-sound field induces
oscillations in the fidelity as a function of the pulse
separation, even in the large-delay regime. The shaded region spans the extrema
of these oscillations, and the solid curve represents
the average over the zero-sound phase $s_0v_Fq_1t_e$.

\subsection{Suppressing zero sound by pulse shaping}

\begin{figure}
	\includegraphics[width=\columnwidth]{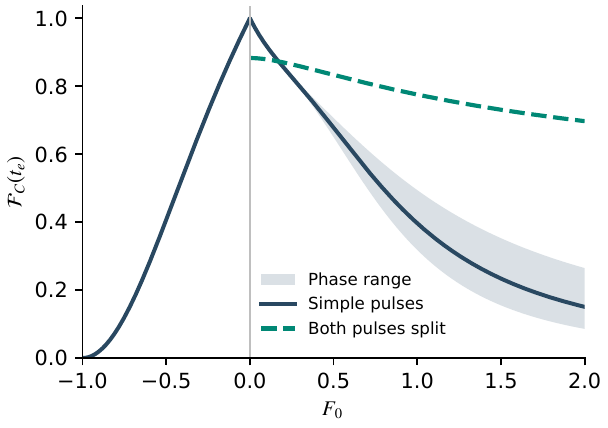}
	\caption{Continuum angular fidelity at $t_e$ as a function
		of $F_0$, in the large-delay limit, with $q_2=2.2q_1$.
		The solid line is Eq.~\eqref{eq:fidelity_attractive} for
		$F_0\leq0$ and the phase average of
		Eq.~\eqref{eq:fidelity_repulsive} for $F_0>0$.
		The shaded band spans the extrema of
		Eq.~\eqref{eq:fidelity_repulsive}.
		The dashed line is Eq.~\eqref{eq:fidelity_split} for both
		pulses split according to Eq.~\eqref{eq:notch}, with
		instantaneous subpulses. Its reference deformation is
		the continuum profile prepared by the first pair.}
	\label{fig:fidelity}
\end{figure}

\begin{figure}
 \includegraphics[width=\columnwidth]{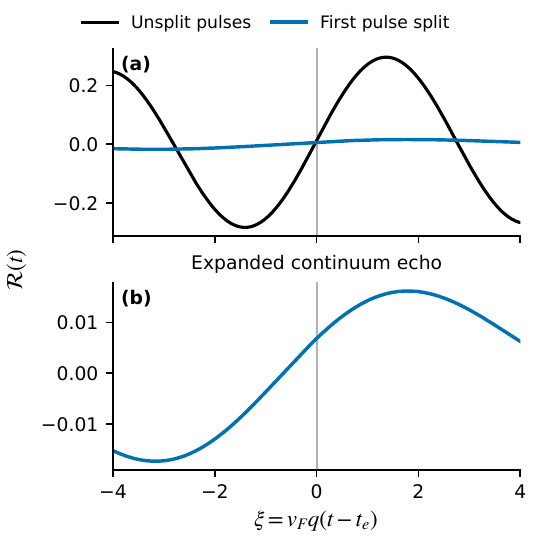}
 \caption{Suppression of the zero-sound resonance by pulse shaping
 in the large-delay limit, for $F_0=1$ and $q_2=2.2q_1$.
 The pulses have Gaussian subenvelopes of time standard deviation
 $0.3/(v_Fq_1)$. (a) Normalized mixed density for unsplit
 pulses (black line) and for the first pulse split according
 to Eq.~\eqref{eq:notch} (blue line). The latter is the filtered
 continuum echo of Eq.~\eqref{eq:E}, with the filter in
 Eq.~\eqref{eq:filter}. (b) The same split-pulse response on an
 expanded vertical scale. The gray line marks $t=t_e$.}
 \label{fig:notch}
\end{figure}

To suppress the excitation of zero sound, we replace
each pulse in Eq.~\eqref{eq:pulse} by two equal
subpulses separated by half the zero-sound period,
\begin{equation}
 f_i(t)=\tfrac12[f(t-d_i/2)+f(t+d_i/2)],
 \label{eq:notch}
\end{equation}
where $d_i=\pi/(v_Fq_i s_0)$ and $f(t)$ is the normalized,
even temporal envelope of a single subpulse. The total
pulse areas and the separation $\tau$ between their
centers remain unchanged.

In Fourier space,
$\widehat f_i(\omega)=\widehat f(\omega)\cos(\omega d_i/2)$.
At the zero-sound frequencies, the oscillations excited
by the two subpulses cancel at linear order.
The continuum remains excited because its frequencies
are smaller in magnitude than the zero-sound frequency.

For arbitrary even pulse envelopes and the dimensionless
frequency $s$, we define
\begin{equation}
 W(s)=\widehat f_1(-v_Fq_1s)\widehat f_2(v_Fq_2s).
 \label{eq:filter}
\end{equation}
At large pulse separations,
the integrand of Eq.~\eqref{eq:E} is multiplied
by $W(\cos\theta)$, and the zero-sound contribution
in Eq.~\eqref{eq:Z} by $W(s_0)$.

If either pulse is split, $W(s_0)=0$, and the leading
zero-sound resonance in the density response vanishes.
Figure~\ref{fig:notch} illustrates this effect for the first
pulse. The lower panel shows the continuum echo on an
expanded scale.

When both pulses are split, the first pair confines the
initial deformation to the continuum, and the second
suppresses the residual deformation generated by its
collective field.

For instantaneous subpulses, each pair introduces
the angular spectral weight
\begin{equation}
 w(\theta)=\cos\left(\frac{\pi\cos\theta}{2s_0}\right).
 \label{eq:split_weight}
\end{equation}
The initial continuum spectral profile, referred to the
center of the first pair, carries the weight $w$, and the
reconstructed spectral profile carries $w^2$.
The resulting fidelity at large pulse separations is
\begin{align}
 \mathcal F_C^{\rm split}(t_e)^{-1}
 &\simeq\frac{\av{\cos^2\theta|A_+|^2w^2}}
 {(1+F_0)^2\av{\cos^2\theta|A_+|^4w^3}^2}
 \nonumber\\
 &\quad\times\big[\av{\cos^2\theta|A_+|^4w^4}
 \nonumber\\
 &\qquad-F_0|\av{\cos\theta|A_+|^2 A_+w^2}|^2\big],
 \label{eq:fidelity_split}
\end{align}
To leading order, the fidelity
is independent of $\tau$. The derivation is given
in Appendix~\ref{app:fidelity}.

The dashed curve in Fig.~\ref{fig:fidelity} shows
the fidelity with both pulses split into instantaneous
subpulses. It approaches $0.883$ as $F_0\to0^+$.
For weak interactions, the original two-pulse protocol
is sufficient to resolve the continuum echo.
For stronger repulsion, the modified protocol improves
the angular fidelity. For example, at $F_0=2$ and $q_2=2.2q_1$,
the fidelity increases from approximately $0.15$
(phase average) to $0.70$.

\section{Experimental perspectives}
\label{sec:experimental_perspectives}

High-mobility two-dimensional electron gases in GaAs/AlGaAs
heterostructures provide a platform for observing electronic
echoes. Electron densities of the order of
$10^{11}\,\mathrm{cm}^{-2}$ and mobilities exceeding
$10^7\,\mathrm{cm}^2/(\mathrm{V\,s})$ have been
achieved~\cite{Chung2021}. Typical Fermi wave vectors and
velocities are $k_F\sim10^8\,\mathrm{m}^{-1}$ and
$v_F\sim2\times10^5\,\mathrm{m/s}$, respectively.
Wave vectors $|\bm q|/k_F\sim10^{-2}$--$10^{-1}$
correspond to spatial modulation periods of the order of
micrometers and frequencies $v_F|\bm q|/(2\pi)$ in the
tens to hundreds of GHz range. For collinear pulses with
$\bm q_2=2\bm q_1$, $|\bm q_1|/k_F\sim10^{-2}$,
and a pulse separation of $50\,\mathrm{ps}$, the echo
time is approximately $100\,\mathrm{ps}$, with a
characteristic width of a few picoseconds.
Transport relaxation times can reach the nanosecond
scale, allowing for echo formation if the angular
harmonics of the deformation remain coherent.

Spatially modulated pulses and time-resolved density
measurements could be implemented using transient optical
gratings~\cite{Yang2011}, patterned metallic
gates~\cite{Otsuji2006}, or near-field electromagnetic
techniques~\cite{Ni2016}.  On-chip experiments in
GaAs-based electron gases have demonstrated the excitation
and detection of plasmons with few-picosecond resolution
at frequencies up to approximately $400\,\mathrm{GHz}$
\cite{Wu2015}. Metallic screening can also be used to
realize effectively short-range density interactions at
small wave vectors.

Electronic echoes could also be investigated in doped
monolayer and bilayer graphene, where the carrier density
can be controlled electrostatically. The larger Fermi
velocity of monolayer graphene leads to higher frequencies
and shorter time scales, which can be accessed using
ultrafast near-field techniques~\cite{Ni2016}.
Another possibility is the quasi-two-dimensional metal
$\mathrm{PdCoO}_2$, where ballistic electron focusing has
been observed~\cite{Bachmann2019}, motivating an extension
of our approach to anisotropic Fermi surfaces.

By varying the wave vectors and the separation between
the pulses, electronic echoes probe different ranges
of angular harmonics of the Fermi-surface deformation.
The attenuation and temporal structure of the echo could
therefore provide information on angular relaxation and
nonlinear quasiparticle dynamics, complementing conventional
linear-response spectroscopy.

\section{Discussion and conclusions}
\label{sec:Discussion}
The dynamics of a Fermi liquid contains much more information than is directly accessible through its density response. The decay of a density modulation through phase mixing can leave dynamical information encoded in the angular deformation of the Fermi surface. In this work, we have developed a nonlinear bosonization approach to electronic echoes that provides a microscopic description of how this information can be recovered through the application of a subsequent perturbation.

The connection between the nonlinear susceptibility and the linear excitation spectrum reveals two distinct mechanisms contributing to the echo response: the refocusing of particle-hole continuum excitations and the coherent mixing of collective modes. Their interplay determines the temporal structure of the density signal. A particularly relevant result is the distinction between the recovery of a macroscopic density modulation and the reconstruction of the underlying Fermi-surface deformation. Pulse shaping allows selective control of collective-mode excitation and thereby of the preparation and retrieval of dynamical memory.

From an experimental perspective, the momentum transfers, the separation between pulses, and their temporal profiles provide independent means of exploring the dynamics of the Fermi surface. The experimental estimates discussed above suggest that such protocols could be implemented in existing electronic systems. Momentum-resolved measurements could distinguish the contributions of continuum and collective excitations, while the dependence of the echo amplitude and temporal profile on the pulse separation could provide information about the persistence of dynamical memory. Extending these measurements to different temperatures would offer an opportunity to investigate the interplay between reversible phase mixing and quasiparticle relaxation.

The sensitivity of electronic echoes to the angular dynamics of the Fermi surface also opens an interesting theoretical direction: the exploration of Fermi liquids with higher angular momentum interactions. Quadrupolar interactions are particularly appealing in this respect. Previous studies have shown that attractive interactions in this channel give rise to a rich collective mode structure, including exceptional points and soft nematic fluctuations in the vicinity of a Pomeranchuk instability \cite{AquinoBarci2019,AquinoBarci2020}. Within the nonlinear bosonization framework, these interactions can affect both the propagation of Fermi-surface deformations and their nonlinear couplings. Understanding how collective mode coalescence and the softening of nematic fluctuations influence the storage and recovery of dynamical information constitutes a natural extension of the present work.

More generally, electronic echoes offer a complementary approach to the spectroscopy of Fermi liquids. While linear spectroscopy primarily characterizes the excitation spectrum, echo spectroscopy probes the dynamics through which information is distributed among the angular degrees of freedom of the Fermi surface and subsequently recovered. This additional perspective could provide access to higher angular momentum Landau interactions, quasiparticle coherence, and relaxation mechanisms.

\section*{Acknowledgments}
We acknowledge partial financial support from the Brazilian funding agencies \emph{Fundação Carlos Chagas Filho de Amparo à Pesquisa do Estado do Rio de Janeiro} (FAPERJ), \emph{Conselho Nacional de Desenvolvimento Científico e Tecnológico} (CNPq), and \emph{Coordenação de Aperfeiçoamento de Pessoal de Nível Superior} (CAPES, Finance Code 001). We also acknowledge support from the INCT project \emph{Advanced Quantum Materials}, supported by CNPq (Grant No.~408766/2024-7), FAPESP (Grant No.~2025/27091-3), and CAPES. R.A. acknowledges partial support from the Brazilian agency FAPESP through a postdoctoral fellowship (Grant No. 2023/05765-7).

\appendix

\section{Nonlinear bosonic action and free angular echo}
\label{app:orbit}

We derive here the nonlinear density operator of
Eq.~\eqref{eq:density} and the bosonic action through cubic
order, Eqs.~\eqref{eq:action2} and \eqref{eq:action3}, used
to obtain the susceptibilities in Sec.~\ref{sec:response}.
We then derive the equation of motion directly for the
Fermi-surface deformation $u$ of Eq.~\eqref{eq:area}.
In this variable the reconstruction of the angular profile
in Sec.~\ref{sec:echo} can be calculated explicitly.
In particular, we recover Eq.~\eqref{eq:angular_echo}
and show that its angular average reproduces the density
echo, Eq.~\eqref{eq:freeecho}.

\subsection{Density and band energy on the canonical orbit}

In the coadjoint orbit construction~\cite{Delacretaz2022},
the bosonic field $\phi$ generates a canonical transformation
of the equilibrium occupation. We denote the latter by
$f_{\rm FS}(\bm k)=\Theta(k_F-k)$, to distinguish it from the
interaction constant $f_0$. The deformed occupation is
$f=e^{-\mathrm{ad}_\phi}f_{\rm FS}$, with
$\mathrm{ad}_\phi A=\{\phi,A\}$ and
\begin{equation}
 \{A,B\}=\bm\nabla_x A\cdot\bm\nabla_k B
         -\bm\nabla_k A\cdot\bm\nabla_x B.
\end{equation}
To relate this parametrization to the radial displacement
$\delta k$ and hence to the density and band energy, we choose $\phi$ independent of the radial
momentum in a neighborhood of the Fermi surface and use
the shorthand
\begin{equation}
 a=\nabla_n\phi,\qquad b=\nabla_t\phi,\qquad
 d=\partial_\theta\phi.
\end{equation}
With $\bm\nabla_k=\bm n\partial_k+
(\bm t/k)\partial_\theta$, the expansion
\begin{equation}
 f=f_{\rm FS}-\{\phi,f_{\rm FS}\}
   +\tfrac12\{\phi,\{\phi,f_{\rm FS}\}\}+O(\phi^3)
\end{equation}
gives
\begin{align}
 f={}& f_{\rm FS}+a\,\delta(k-k_F)
       -\frac{a^2}{2}\delta'(k-k_F)
       \nonumber \\
 &-\frac{b\,\partial_\theta a-d\,\nabla_t a}{2k_F}
       \delta(k-k_F)+O(\phi^3).
\end{align}
A weak deformation of the circular Fermi surface can also
be written as $f=\Theta(k_F+\delta k-k)$.
Expanding this shifted step function and comparing the
coefficients of $\delta(k-k_F)$ and $\delta'(k-k_F)$
yields
\begin{equation}
 \delta k=a-\frac{b\,\partial_\theta a
                 -d\,\nabla_t a}{2k_F}+O(\phi^3).
\end{equation}
The first term is the usual displacement of linear
bosonization; the second describes the change in the
radial boundary produced by tangential canonical motion.

For a parabolic band, Eq.~\eqref{eq:area} implies
$u=v_F\delta k+(\delta k)^2/(2m)$. In terms of $\phi$,
\begin{equation}
 u=v_F a+\frac{v_F}{2k_F}
 \big[a^2-b\,\partial_\theta a+d\,\nabla_t a\big]
 +O(\phi^3).
 \label{eq:app_u_phi}
\end{equation}
To obtain the density, we use the exact relation
$\delta\rho=\nu_F\av{u}$ [Eq.~\eqref{eq:mean-u}].
The identity $\partial_\theta b=-a+\nabla_t d$
and integration by parts over the periodic angle give
\begin{align}
 \av{a^2-b\,\partial_\theta a+d\,\nabla_t a}
 &=\av{a\,\nabla_t d+d\,\nabla_t a}
  \nonumber\\
 &=\av{\nabla_t(ad)}.
\end{align}
Consequently,
\begin{equation}
 \delta\rho=\nu_F v_F\av{a}
 +\frac{\nu_F v_F}{2k_F}\av{\nabla_t(ad)}
 +O(\phi^3),
\end{equation}
which gives precisely $\rho_1$ and $\rho_2$ in
Sec.~\ref{sec:response}, including Eq.~\eqref{eq:density}.

The same deformation determines the contribution of the
band Hamiltonian to the action. At fixed $\bm x$,
the excess band energy density, measured from $\mu$,
is
\begin{align}
 \mathcal E_{\rm band}
 &=\int_0^{2\pi}\frac{\dd\theta}{(2\pi)^2}
 \int_{k_F}^{k_F+\delta k} k\,\dd k\,
 \frac{k^2-k_F^2}{2m}\\
 &=\frac{\nu_F}{2}\av{u^2}.
  \nonumber
\end{align}
Thus the energy is exactly quadratic in $u$, but it
contains cubic terms when expressed in $\phi$. Substituting
Eq.~\eqref{eq:app_u_phi} gives
\begin{align}
 \mathcal E_{\rm band}={}&
 \frac{\nu_F v_F^2}{2}\av{a^2}
  \nonumber\\
 &+\frac{\nu_F v_F^2}{2k_F}
 \av{a^3-ab\,\partial_\theta a+ad\,\nabla_t a}
 +O(\phi^4).
\end{align}
The two derivative terms in the cubic contribution simplify
after integration over space and angle. Assuming periodic
boundary conditions or vanishing boundary terms at
spatial infinity,
\begin{align}
 -\int\dd^2x\,\av{ab\,\partial_\theta a}
 &=\frac12\int\dd^2x\,\av{a^2\partial_\theta b},
  \nonumber\\
 \int\dd^2x\,\av{ad\,\nabla_t a}
 &=-\frac12\int\dd^2x\,\av{a^2\nabla_t d}.
\end{align}
Using $\partial_\theta b-\nabla_t d=-a$, we obtain
\begin{equation}
 H_{\rm band}=\nu_F v_F^2\int\dd^2x\,
 \left[\frac12\av{a^2}+\frac{1}{4k_F}\av{a^3}\right]
 +O(\phi^4).
\end{equation}
The negative of this Hamiltonian in the action reproduces
the band terms in Eqs.~\eqref{eq:action2} and
\eqref{eq:action3}.

\subsection{Wess--Zumino--Witten term and source coupling}

To complete the action, we need the term that determines
the dynamics of the canonical orbit. For $g=\exp(-\phi)$,
the WZW term can be written as the phase-space pairing
\begin{equation}
 S_{\rm WZW}=\int\dd t\,\dd^2x\,
 \frac{\dd^2k}{(2\pi)^2}\,
 f_{\rm FS}\,g^{-1}\partial_t g.
\end{equation}
Expanding the Maurer--Cartan form to cubic order gives
\begin{align}
 g^{-1}\partial_t g={}&-\partial_t\phi
 -\tfrac12\{\phi,\partial_t\phi\}
  \nonumber\\
 &-\tfrac16\{\phi,\{\phi,\partial_t\phi\}\}
 +O(\phi^4).
\end{align}
The first term is a total time derivative and does not
affect the equations of motion with fixed endpoints.
The remaining terms can be reduced to Fermi-surface
integrals by using the phase-space integration-by-parts
identity
\begin{align}
 \int\frac{\dd^2x\,\dd^2k}{(2\pi)^2}
 f_{\rm FS}\{\phi,X\}
 &=\int\frac{\dd^2x\,\dd^2k}{(2\pi)^2}
 X\{f_{\rm FS},\phi\}
  \nonumber\\
 &=\nu_F v_F\int\dd^2x\,\av{a X|_{k_F}},
\end{align}
where $\{f_{\rm FS},\phi\}=a\,\delta(k-k_F)$.
For the cubic term, we also use
\begin{equation}
 \{\phi,\partial_t\phi\}\big|_{k_F}
 =\frac{1}{k_F}(b\,\partial_t d-d\,\partial_t b).
\end{equation}
These two identities give
\begin{align}
 S_{\rm WZW}={}&-\nu_F v_F\int_{t,\bm x}
 \left[\frac12\av{a\,\partial_t\phi}\right.\nonumber\\
 &\left.\qquad+\frac{1}{6k_F}
 \av{a(b\,\partial_t d-d\,\partial_t b)}\right]
 +O(\phi^4).
\end{align}
This reproduces the time-derivative terms in
Eqs.~\eqref{eq:action2} and \eqref{eq:action3}.

Finally, the interaction and external Hamiltonians
depend only on the density. Inserting
$\delta\rho=\rho_1+\rho_2+O(\phi^3)$ and counting $U$
as first order gives
\begin{align}
 H_{\rm int}+H_{\rm ext}
 =\int\dd^2x\,\big[
 &\tfrac{f_0}{2}\rho_1^2+U\rho_1
  \nonumber\\
 &+f_0\rho_1\rho_2+U\rho_2\big]+O(\phi^4).
\end{align}
Together with the band and WZW terms derived above,
this completes the expansion of the action. In particular,
the cubic action $S_3$ and the quadratic density
$\rho_2$ contain all the vertices entering the
tree-level three-point response calculated in
Appendix~\ref{app:diagrams}.

\subsection{Equation of motion and reconstruction of the free deformation}

The density susceptibility determines the response of
the angular average of $u$, but the angular fidelity
in Sec.~\ref{sec:echo} requires the full deformation.
For this purpose it is convenient to work directly with
the occupation rather than with the field $\phi$.
Stationarity of the canonical-orbit action gives the
collisionless kinetic equation
\begin{equation}
 \partial_t f+\{f,h\}=0,\qquad
 h=\xi_{\bm k}+V,\qquad V=U+F_0\av{u}.
\end{equation}
The potential $V$ includes both the external field
and the mean field induced by the deformation, because
$f_0\delta\rho=F_0\av{u}$.

For collinear modulations, set $c=\cos\theta$ and
$R=k_F+\delta k$. Substituting $f=\Theta(R-k)$ into
the kinetic equation and evaluating the coefficient of
$\delta(R-k)$ gives the equation for the moving boundary,
\begin{align}
 \partial_t R+\frac{R}{m}c\,\partial_x R
 =-\left(c+\frac{\sin\theta}{R}\partial_\theta R\right)
 \partial_x V.
\end{align}
In the energy-valued variable of Eq.~\eqref{eq:area},
$u=(R^2-k_F^2)/(2m)$, this equation becomes
\begin{equation}
 \partial_t u+\frac{R}{m}c\,\partial_x(u+V)
 +\frac{\sin\theta}{R}\partial_\theta u\,\partial_x V=0.
\end{equation}
Expanding $R/m=v_F+u/k_F+O(u^2)$ and keeping all terms
through second order in the deformation and the potential,
we arrive at
\begin{multline}
 \partial_t u+v_F\cos\theta\,\partial_x(u+V)\\
 =-\frac{1}{k_F}\big[\cos\theta\,u\partial_x u\\
 +(\cos\theta\,u+\sin\theta\,\partial_\theta u)\partial_x V\big].
 \label{eq:ueq}
\end{multline}
The linear part is Eq.~\eqref{eq:linear_u}.
The first nonlinear term describes the change in streaming
velocity with the deformation, while the second describes
the nonlinear deformation induced by the total force.
Both contribute to the free angular echo derived below.
Appendix~\ref{app:fidelity} obtains the interacting angular
response directly from the bosonic action.

We now solve Eq.~\eqref{eq:ueq} for the free liquid
($F_0=0$) in the two-impulse protocol of
Eq.~\eqref{eq:pulse}. We select the input Fourier
components $-q_1$ and $q_2$ and the outgoing
component $q=q_2-q_1$, with $q_2>q_1>0$.
The potentials in these channels are
$U_1=B_1\delta(t)e^{-\ii q_1x}$ and
$U_2=B_2\delta(t-\tau)e^{\ii q_2x}$.
Let $u_1$ and $u_2$ denote the first-order Fourier
amplitudes in the respective input channels, and
$u_{12}$ the coefficient at $q$ of order $B_1B_2$.
From the linear equation, after each pulse,
\begin{align}
 u_1(\theta,t)&=\ii v_Fq_1B_1 c\,e^{\ii v_Fq_1tc},\\
 u_2(\theta,t)&=-\ii v_Fq_2B_2 c\,
 e^{-\ii v_Fq_2(t-\tau)c}.
\end{align}
The mixed amplitude is zero before the second pulse.
At $t=\tau$, the force term in Eq.~\eqref{eq:ueq}
acts on the preexisting deformation $u_1$ and gives
the jump
\begin{equation}
 u_{12}(\tau^+)=-\frac{\ii q_2 B_2}{k_F}
 (c+\sin\theta\,\partial_\theta)u_1(\tau^-).
\end{equation}
Writing $\lambda=v_Fq_1\tau$ and
$P=q_1q_2B_1B_2/m$, we obtain
\begin{equation}
 u_{12}(\tau^+)=P e^{\ii\lambda c}
 [\cos(2\theta)-\ii\lambda c(1-c^2)].
 \label{eq:app_echo_jump}
\end{equation}
The term proportional to $\lambda$ results from the angular
derivative acting on the phase accumulated during the delay.

After the second impulse, the external field vanishes.
The mixed deformation still evolves nonlinearly, because
the two first-order deformations enter the streaming term
in Eq.~\eqref{eq:ueq}:
\begin{equation}
 (\partial_t+\ii v_Fqc)u_{12}
 =-\frac{\ii q}{k_F}c\,u_1u_2,\qquad t>\tau.
\end{equation}
The source on the right has exactly the same streaming
phase as the homogeneous solution. Integrating from
$\tau$ to $t$ therefore gives
\begin{align}
 u_{12}(\theta,t)={}&
 e^{-\ii v_Fqc(t-\tau)}u_{12}(\theta,\tau^+)
  \nonumber\\
 &-\ii P v_Fq(t-\tau)c^3
 e^{\ii\lambda c-\ii v_Fq(t-\tau)c}.
\end{align}
The first term propagates the deformation generated at the
second pulse, while the second accumulates continuously
after that pulse. With
$\xi=v_Fq(t-t_e)=v_Fq(t-\tau)-\lambda$,
where $t_e$ is given by Eq.~\eqref{eq:te},
the sum is
\begin{equation}
 u_{12}=P e^{-\ii\xi c}
 \big[\cos(2\theta)-\ii(\lambda c+\xi c^3)\big].
\end{equation}
This is Eq.~\eqref{eq:angular_echo}. At $t=t_e$,
the streaming phases cancel, leaving a dipolar term
proportional to $\lambda$ and a finite quadrupolar term.

To obtain the free density response of Eq.~\eqref{eq:freeecho}
from the angular solution, we use periodicity:
\begin{align}
 0&=\av{\partial_\theta
       (\sin\theta\,c\,e^{-\ii\xi c})}
        \nonumber\\
  &=\av{[\cos(2\theta)+\ii\xi c(1-c^2)]
         e^{-\ii\xi c}}.
\end{align}
Using this identity and $\av{c\,e^{-\ii\xi c}}
=-\ii J_1(\xi)$, we find
\begin{align}
 \delta\rho_{12}^{(0)}
 &=\nu_F\av{u_{12}}
 =-\ii\nu_F P(\lambda+\xi)\av{c\,e^{-\ii\xi c}}
  \nonumber\\
 &=-\frac{\nu_F v_F B_1B_2}{m}
 q_1q_2q(t-\tau)J_1(\xi).
\end{align}
This agrees with the density echo obtained independently
from the three-point susceptibility in Sec.~\ref{sec:echo}.
The angular solution also provides the full profile used
to quantify memory retrieval.

\section{Derivation of the retarded three-point susceptibility}
\label{app:diagrams}

The purpose of this appendix is to derive the second-order
density susceptibility from the nonlinear bosonic action
of Sec.~\ref{sec:response}. Our main goals are to reproduce
Eq.~\eqref{eq:chi0} for the free Fermi gas and to establish
the three-dielectric-factor result, Eq.~\eqref{eq:chi2},
for a nonzero Landau interaction. In particular, we show
how the cubic band and Wess--Zumino--Witten (WZW) vertices
in Eq.~\eqref{eq:action3} combine with the quadratic density
operator in Eq.~\eqref{eq:density}. All three contributions enter already at $F_0=0$.

\subsection{Schwinger--Keldysh contour and retarded response}

\begin{figure}[t]
 \centering
 \begin{tikzpicture}[x=1cm,y=1cm,font=\small,line width=0.8pt]
  \draw[->] (0,0) -- (6.45,0) node[right] {$t$};
  \draw[->] (0.7,0.70) -- (3.55,0.70);
  \draw[rounded corners=4pt] (3.55,0.70) -- (5.65,0.70)
    -- (5.65,-0.70) -- (0.7,-0.70);
  \draw[<-] (2.0,-0.70) -- (3.55,-0.70);
  \draw[dotted] (0.7,-0.79) -- (0.7,0.79);

  \node[above] at (2.9,0.70) {$\mathcal C_+:\ \phi_+,U_+$};
  \node[below] at (2.9,-0.70) {$\mathcal C_-:\ \phi_-,U_-$};
  \node[fill=white,inner sep=1pt,below right] at (0.7,0) {$t_i$};
  \node[fill=white,inner sep=1pt,below left] at (5.65,0) {$t_f$};
 \end{tikzpicture}
 \caption{Closed real-time Schwinger--Keldysh contour.
 The forward ($+$) and backward ($-$) branches carry
 independent sources; the reversed orientation of
 $\mathcal C_-$ gives the relative minus sign in
 the contour action. The physical limit is $U_+=U_-$.}
 \label{fig:keldysh_contour}
\end{figure}
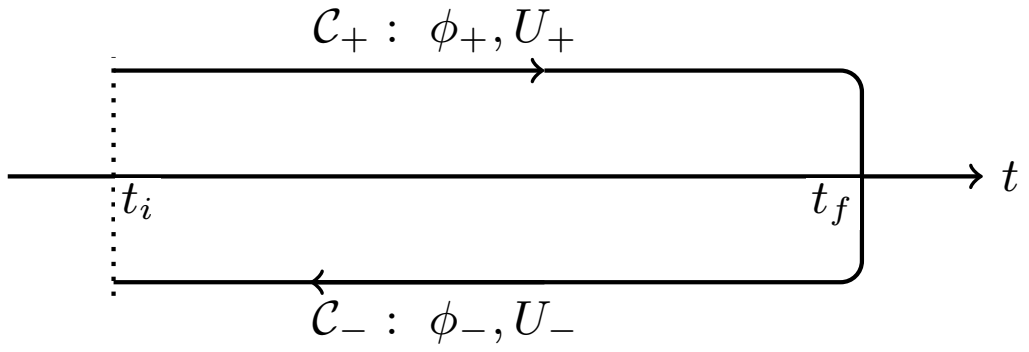

Our starting point is the fully retarded three-point function
in Eq.~\eqref{eq:kubo}. To derive it from the bosonic action,
we introduce independent fields $\phi_+,\phi_-$ and sources
$U_+,U_-$ on the forward and backward branches of the
Schwinger--Keldysh contour $\mathcal C$, shown in
Fig.~\ref{fig:keldysh_contour}. The contour starts at
$t_i$, before the sources are applied, runs forward to
$t_f$, after the observation, and returns to $t_i$.
The initial state is the equilibrium density matrix.
The fields on the two branches are identified at the
turning point $t_f$.

The contour generating functional and action are
\begin{align}
 Z[U_+,U_-]&=\int_{\mathcal C}\mathcal D\phi\,
 \exp\big(\ii S_{\mathcal C}[\phi_+,\phi_-;U_+,U_-]\big),
\end{align}
where
\begin{equation}
 S_{\mathcal C}=S[\phi_+,U_+]-S[\phi_-,U_-].
\end{equation}

The contour integral is understood to include the initial
equilibrium density matrix and the matching at $t_f$.
Equivalently, the source term on the contour is
$-\int_{\mathcal C} U\delta\rho$. In terms of the
classical and quantum components,
\begin{align}
 \phi_{\rm cl}&=\tfrac12(\phi_++\phi_-),&
 \phi_{\rm q}&=\phi_+-\phi_-,
  \\
 U_{\rm cl}&=\tfrac12(U_++U_-),&
 U_{\rm q}&=U_+-U_-,
\end{align}
this source term is
\begin{equation}
 -\int_{t,\bm x}
 (U_{\rm q}\delta\rho_{\rm cl}
  +U_{\rm cl}\delta\rho_{\rm q}),
\end{equation}
where the classical and quantum density components are
defined by the same sum and difference of branch
densities. In particular, these components are constructed
from the full nonlinear density on each branch.

With $W=-\ii\ln Z$, the physical density is obtained by
differentiating with respect to $U_{\rm q}$ and then
setting $U_{\rm q}=0$:
\begin{equation}
 \langle\delta\rho(3)\rangle_U=
 -\left.\frac{\delta W}{\delta U_{\rm q}(3)}
 \right|_{U_{\rm cl}=U,\,U_{\rm q}=0}.
\end{equation}
Two further derivatives with respect to the physical
source $U_{\rm cl}$ give
\begin{equation}
 \chi^{(2)}(3;1,2)=
 -\left.\frac{\delta^3 W}
 {\delta U_{\rm q}(3)\delta U_{\rm cl}(1)
                   \delta U_{\rm cl}(2)}\right|_{U_\pm=0}.
\end{equation}
This contour combination gives the two time orderings
of the nested commutator in Eq.~\eqref{eq:kubo}.
It selects the response with a single measured density
and two causal source insertions.

At tree level $W$ is the action evaluated at the
contour saddle point. To third order in the sources
one only needs the cubic contour action
\begin{equation}
 W^{(3)}=S_3[\phi_+^{(1)},U_+]
         -S_3[\phi_-^{(1)},U_-],
\end{equation}
where $\phi_\pm^{(1)}$ are the linear saddle-point fields.
The second-order correction to the fields does not
contribute through $S_2$, because the linear solution
makes the quadratic contour action stationary.
Expanding the branch difference about the classical
fields gives
\begin{align}
 S_{3,\mathcal C}={}&
 \int_{t,\bm x,\theta}\phi_{\rm q}
 \frac{\delta S_3}{\delta\phi_{\rm cl}}
 +\int_{t,\bm x}U_{\rm q}
 \frac{\delta S_3}{\delta U_{\rm cl}}
  \nonumber\\
 &+O\big((\phi_{\rm q},U_{\rm q})^3\big).
\end{align}
Here $\int_{t,\bm x,\theta}=\int\dd t\,\dd^2x\,
\dd\theta/(2\pi)$, with the functional derivative
defined in this measure. Both derivatives are evaluated
on the classical fields and sources. Only the terms linear in the quantum
components are selected by the single $U_{\rm q}$
derivative at the physical limit.

The classical linear field generated by $U_{\rm cl}$
has the retarded prescription of Eq.~\eqref{eq:a}.
The quantum field generated by $U_{\rm q}$ has the
advanced prescription, as follows from the transposed
linear equation on the contour. Thus, in Fourier space,
the two input labels carry retarded denominators, and
the measured-density leg, written as incoming, carries
an advanced denominator. Any classical-field term
proportional to $U_{\rm q}$ drops out of the cubic
action at this order, since it multiplies a quantum
component that vanishes at the physical limit.

Explicitly, take all Fourier labels as incoming,
$Q_i=(q_i,\omega_i)$, with $Q_0=-Q=-Q_1-Q_2$.
The source insertions are on legs $1,2$, and the
measured density is on leg $0$. The prescriptions
just derived can be implemented by taking
\begin{equation}
 \operatorname{Im}\omega_{1,2}>0,\qquad
 \operatorname{Im}\omega_0
 =-\operatorname{Im}(\omega_1+\omega_2)<0,
\end{equation}
and then approaching real frequencies. With
$D_i=\omega_i-v_Fq_i\cos\theta$, one has
$D_0=-D(Q,\theta)$, so the outgoing physical
denominator is retarded. The same continuation
applies to the dielectric functions. This connects
the contour calculation directly to the denominators
used in the derivation of Eq.~\eqref{eq:chi0} below.

\begin{figure}[t]
 \centering
 \begin{tikzpicture}[x=1cm,y=1cm,font=\small,line width=0.75pt,
   lin/.style={circle,draw,fill=white,inner sep=0pt,minimum size=4.6pt},
   cubic/.style={circle,draw,fill=black!8,inner sep=1pt,minimum size=17pt},
   quad/.style={rectangle,draw,fill=black!8,inner sep=1.7pt}]
  \begin{scope}[shift={(0,0)}]
   \node[anchor=west,font=\small\bfseries] at (-0.24,2.98) {(a)};
   \node[lin,label=above:{$1$}] (a1) at (0.40,2.30) {};
   \node[lin,label=above:{$2$}] (a2) at (2.85,2.30) {};
   \node[cubic] (av) at (1.625,1.26) {$H$};
   \node[lin,label=below:{$0$}] (a0) at (1.625,0.16) {};
   \draw (a1)--(av) (a2)--(av) (av)--(a0);
   \node at (1.625,-0.52) {Band vertex};
  \end{scope}
  \begin{scope}[shift={(3.93,0)}]
   \node[anchor=west,font=\small\bfseries] at (-0.24,2.98) {(b)};
   \node[lin,label=above:{$1$}] (b1) at (0.40,2.30) {};
   \node[lin,label=above:{$2$}] (b2) at (2.85,2.30) {};
   \node[cubic] (bv) at (1.625,1.26) {$W$};
   \node[lin,label=below:{$0$}] (b0) at (1.625,0.16) {};
   \draw (b1)--(bv) (b2)--(bv) (bv)--(b0);
   \node at (1.625,-0.52) {WZW vertex};
  \end{scope}
  \begin{scope}[shift={(0,-4.0)}]
   \node[anchor=west,font=\small\bfseries] at (-0.24,2.98) {(c)};
   \node[lin,label=above:{$j$}] (c1) at (0.40,2.30) {};
   \node[lin,label=above:{$r$}] (c2) at (2.85,2.30) {};
   \node[quad,label=below:{$i$}] (cv) at (1.625,0.36) {$\rho_2$};
   \draw (c1)--(cv) (c2)--(cv);
   \node at (1.625,-0.63) {Density insertion};
  \end{scope}
  \begin{scope}[shift={(3.93,-4.0)}]
   \node[anchor=west,font=\small\bfseries] at (-0.24,2.98) {(d)};
   \node[lin,label=above:{$j$}] (d1) at (0.40,2.30) {};
   \node[lin,label=above:{$r$}] (d2) at (2.85,2.30) {};
   \node[quad] (dv) at (1.625,1.44) {$\rho_2$};
   \node[lin,label=right:{$\rho_1$}] (dl) at (1.625,0.66) {};
   \node[lin,label=below:{$i$}] (d0) at (1.625,0.16) {};
   \draw (d1)--(dv) (d2)--(dv);
   \draw[densely dashed] (dv)--(dl)
      node[midway,left,inner sep=2pt] {$f_0$};
   \draw (dl)--(d0);
   \node at (1.625,-0.63) {Interaction correction};
  \end{scope}
 \end{tikzpicture}
 \caption{Contributions to the retarded three-point response.
 (a) Band and (b) WZW vertices of Eq.~\eqref{eq:action3}.
 (c) Quadratic density, Eq.~\eqref{eq:density}, at insertion $i$.
 (d) Its interaction partner from $f_0\rho_1\rho_2$ in
 Eq.~\eqref{eq:action3}. Open circles and solid lines denote
 linear density insertions and bosonic propagators.
 The dashed line represents $f_0$. In (c,d), $i=0,1,2$ and
 $j,r$ label the other two legs; $Q_0=-Q$.}
 \label{fig:nonlinear_vertices}
\end{figure}
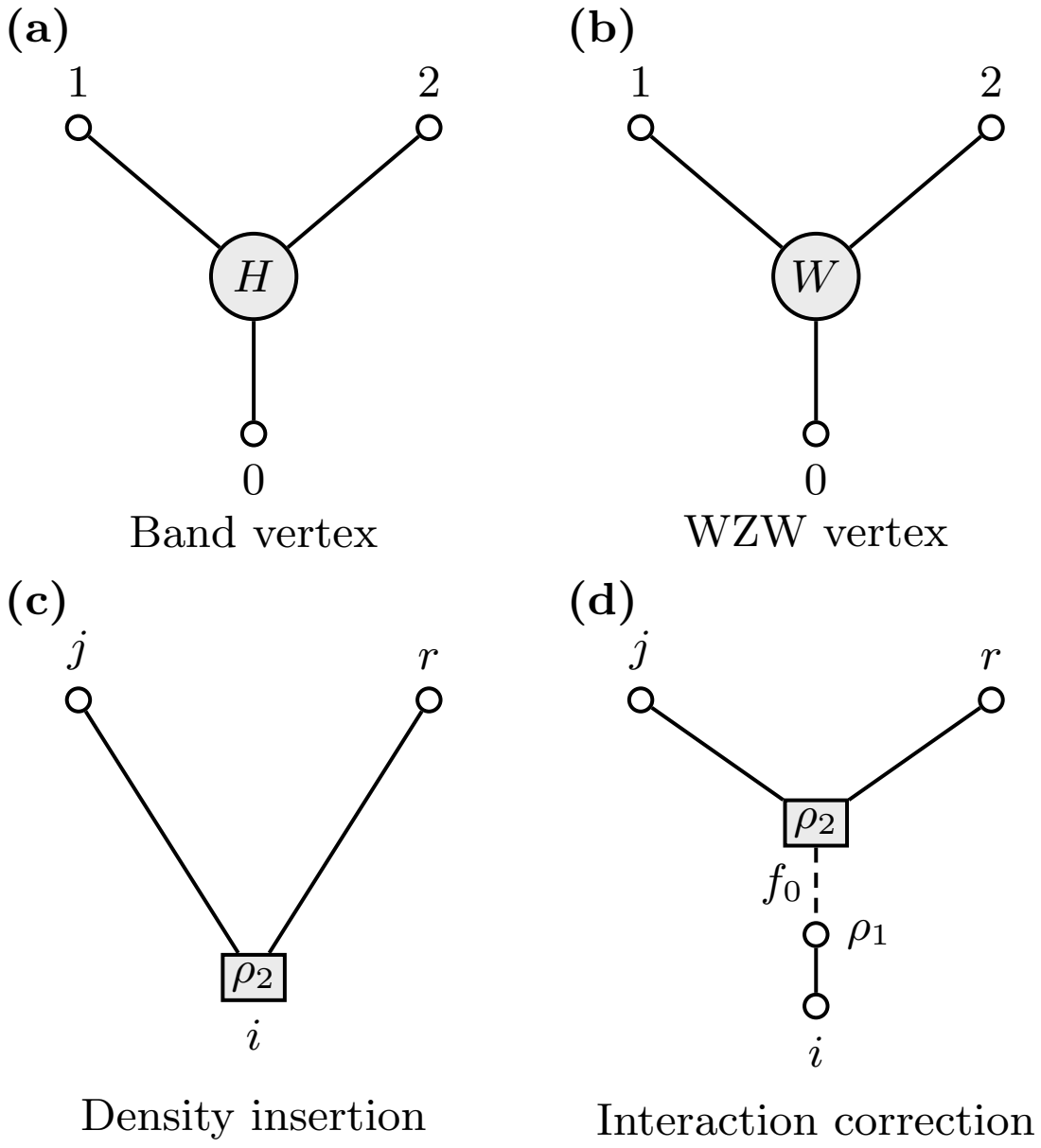

We use $c=\cos\theta$ and the shorthand
\begin{equation}
 K=q_0q_1q_2,\quad \mathcal D=D_0D_1D_2.
\end{equation}
Momentum and frequency conservation imply
$\sum_i q_i=\sum_i\omega_i=\sum_i D_i=0$.
At a density contraction the linear bosonic field per
unit source is
$\phi_i=-\ii/[D_i\varepsilon_i]$, where $\varepsilon_i$
is the dielectric function on the corresponding leg,
with the continuation just specified.
Figure~\ref{fig:nonlinear_vertices} summarizes the
contributions at this order.

\subsection{Free three-point susceptibility}

Set $F_0=0$, so $\varepsilon_i=1$.
For each linear field we use the shorthand
\begin{align}
 a_i&=\nabla_n\phi_i=\frac{q_ic}{D_i},&
 b_i&=\nabla_t\phi_i=-\frac{q_i\sin\theta}{D_i},\\
 d_i&=\partial_\theta\phi_i
     =\frac{\ii v_Fq_i\sin\theta}{D_i^2},&
 \partial_t\phi_i&=-\ii\omega_i\phi_i .
\end{align}
The free susceptibility is the sum of the three types of
vertices in Fig.~\ref{fig:nonlinear_vertices}(a)--(c):
$\chi_0^{(2)}=\chi_H+\chi_W+\chi_\rho$.
Below we obtain each term by extracting the coefficient
of the product of the three distinct source amplitudes
in the negative of the cubic on-shell action, with the
retarded continuation specified above. This accounts
for all permutations of the external legs.

\paragraph{Band vertex.}
The band term of Eq.~\eqref{eq:action3} is proportional
to $\av{(\nabla_n\phi)^3}$. There are $3!$ assignments
of the three labels to the three fields. Its contribution
is therefore
\begin{align}
 \chi_H
 &=\frac{\nu_Fv_F^2}{4k_F}\,6\av{a_0a_1a_2}
  \nonumber\\
 &=\frac{\nu_Fv_F^2}{k_F}K
   \av{\frac{3c^3}{2\mathcal D}}.
\end{align}

\paragraph{WZW vertex.}
The WZW term couples normal, tangential and angular
derivatives. Inserting the three linear fields into
Eq.~\eqref{eq:action3} gives
\begin{align}
 \chi_W&=\frac{\nu_Fv_F}{6k_F}
 \sum_{i,j,r}^{\prime}
 \av{a_i b_j d_r[-\ii(\omega_r-\omega_j)]}
  \nonumber\\
 &=-\frac{\nu_Fv_F^2}{6k_F}K
 \av{\frac{c(1-c^2)}{\mathcal D}
        \sum_{i,j,r}^{\prime}\frac{\omega_r-\omega_j}{D_r}} .
\end{align}
The prime denotes ordered triples of distinct indices
from $\{0,1,2\}$. For fixed $r$, frequency conservation
gives $\sum_{j\ne r}(\omega_r-\omega_j)=3\omega_r$.
Consequently,
\begin{equation}
 \chi_W=-\frac{\nu_Fv_F^2}{2k_F}K
 \av{\frac{c(1-c^2)}{\mathcal D}
            \sum_{r=0}^2\frac{\omega_r}{D_r}}.
\end{equation}

\paragraph{Quadratic density insertions.}
The remaining contribution comes from $U\rho_2$,
with $\rho_2$ given by Eq.~\eqref{eq:density}.
For a source on leg $i$, the other two labels $j,r$
enter the product $\nabla_n\phi\,\partial_\theta\phi$.
The tangential derivative acts on the product as a whole,
giving $-\ii(q_j+q_r)\sin\theta=\ii q_i\sin\theta$.
Thus
\begin{align}
 \chi_\rho
 &=\frac{\nu_Fv_F}{2k_F}
 \sum_{i,j,r}^{\prime}\av{\ii q_i\sin\theta\,a_jd_r}
  \nonumber\\
 &=-\frac{\nu_Fv_F^2}{2k_F}K
 \av{\frac{c(1-c^2)}{\mathcal D}
               \sum_{i,r:\,i\ne r}\frac{D_i}{D_r}} .
\end{align}
Since $\sum_{i\ne r}D_i=-D_r$, summing over $r$
yields $-3$. We obtain
\begin{equation}
 \chi_\rho=\frac{\nu_Fv_F^2}{k_F}K
 \av{\frac{3c(1-c^2)}{2\mathcal D}}.
\end{equation}
The sum includes the quadratic density insertion on
each of the three legs.

\paragraph{Sum of the three contributions.}
Using $\omega_i=D_i+v_Fq_ic$, we find
\begin{align}
 \chi_0^{(2)}=\frac{\nu_Fv_F^2}{k_F}K\,
 \Bigg\langle\frac{1}{\mathcal D}\Bigg[
 \frac32c^3\Bigg.
  \nonumber\\
 \Bigg.\qquad -\frac{v_F}{2}c^2(1-c^2)
 \sum_i\frac{q_i}{D_i}\Bigg]\Bigg\rangle_\theta .
\end{align}
The apparently different angular structures of the vertices
can now be combined using
\begin{align}
 \frac12\partial_\theta\left(
 \frac{c^2\sin\theta}{\mathcal D}\right)
 =\frac{1}{\mathcal D}\left[
 \frac32c^3-c
 -\frac{v_F}{2}c^2(1-c^2)\sum_i\frac{q_i}{D_i}\right].
\end{align}
Its angular average vanishes because the integrand is
a total derivative of a periodic function. We thus obtain
\begin{equation}
 \chi_0^{(2)}=\frac{\nu_F v_F^2}{k_F}
 K\av{\frac{c}{\mathcal D}}.
\end{equation}
Finally, $q_0=-q$ and $D_0=-D(Q,\theta)$, so
\begin{align}
 \chi_0^{(2)}(Q;Q_1,Q_2)
 &=\frac{\nu_Fv_F^2}{k_F}q_1q_2q\,
 \av{\frac{c}{D(Q)D_1D_2}}.
\end{align}
This is precisely Eq.~\eqref{eq:chi0}, prior to the
explicit angular integration given in
Eq.~\eqref{eq:chi0_explicit}. Its compact form is a
consequence of the combined band, WZW and density
contributions.

\subsection{Interacting three-point susceptibility}

We now establish Eq.~\eqref{eq:chi2} for finite $F_0$.
The linear solution in Eq.~\eqref{eq:a} implies that
each bosonic field per unit source acquires a factor
$\varepsilon_i^{-1}$. Since $\varepsilon_i$ is independent
of $\theta$, it commutes with the angular derivatives
at the vertices. Both $\chi_H$ and $\chi_W$ therefore
acquire the product $(\varepsilon_0\varepsilon_1
\varepsilon_2)^{-1}$.

For a quadratic density insertion with source label $i$,
the two fields on legs $j,r$ acquire the factors
$\varepsilon_j^{-1}\varepsilon_r^{-1}$. The third factor follows from the two terms involving
$\rho_2$ in Eq.~\eqref{eq:action3}, which enter in the combination
\begin{equation}
 U\rho_2+f_0\rho_1\rho_2=(U+f_0\rho_1)\rho_2 .
\end{equation}
In the linear solution,
$\rho_1(Q_i)=\chi_{0,i}U(Q_i)/\varepsilon_i$,
with $\chi_{0,i}$ the free linear susceptibility.
Hence the total potential on leg $i$ satisfies
\begin{equation}
 U(Q_i)+f_0\rho_1(Q_i)=
 \left(1+f_0\frac{\chi_{0,i}}{\varepsilon_i}\right)U(Q_i)
 =\frac{U(Q_i)}{\varepsilon_i}.
\end{equation}
This is the diagrammatic role of the interaction partner
in Fig.~\ref{fig:nonlinear_vertices}(d): it completes the
dielectric dressing of the quadratic density insertion
in panel (c).

We have thus shown that each of the three free
contributions acquires exactly the same product of
inverse dielectric functions. Since the incoming
leg $0$ corresponds to $-Q$, its dielectric function
with the specified continuation is $\varepsilon(Q)$.
Summing all the diagrams, we obtain
\begin{equation}
 \chi^{(2)}(Q;Q_1,Q_2)=
 \frac{\chi_0^{(2)}(Q;Q_1,Q_2)}
 {\varepsilon(Q)\varepsilon(Q_1)\varepsilon(Q_2)}.
\end{equation}
This reproduces Eq.~\eqref{eq:chi2}: the three dielectric
factors dress the two input deformations and the outgoing
density fluctuation, while the free three-point susceptibility
determines the nonlinear mixing.

\section{Continuum fidelity from the bosonic response}
\label{app:fidelity}

We derive Eqs.~\eqref{eq:fidelity_attractive},
\eqref{eq:fidelity_repulsive}, and \eqref{eq:fidelity_split}
directly from the bosonic action. The essential step is to
calculate the angularly resolved response of $u(\theta)$.

\subsection{Angularly resolved nonlinear susceptibility}

We introduce an auxiliary source $J(\theta)$ coupled to
$\nu_F u[\phi](\theta)$, with $u[\phi]$ given by
Eq.~\eqref{eq:app_u_phi}. Following Appendix~\ref{app:diagrams},
the angular response is obtained by differentiating the
generating functional once with respect to the quantum
component of $J$ and twice with respect to the classical
external potential.

We use $Q_i=(q_i,\omega_i)$, $Q=Q_1+Q_2$ and
$D_i=D(Q_i,\theta)$ as in Sec.~\ref{sec:response},
and write $D=D(Q,\theta)$.
Inserting $\phi_i=-\ii U_i/D_i$ for the two input fields and
$\phi_0=-\ii J/D_0$ on the outgoing leg ($Q_0=-Q$),
we evaluate the band, WZW and quadratic density vertices.
Since $J$ depends on $\theta$, the density insertion must be
taken from Eq.~\eqref{eq:app_u_phi} before angular integration.
Integrating by parts the terms containing $\partial_\theta J$
gives the free response of $u(\theta)$ per product of the external sources,
\begin{equation}
 K_0(\theta)=\frac{v_Fq_1q_2}{k_F}
 \left[\frac{v_Fq\cos\theta}{DD_1D_2}+
 \partial_\theta\left(\frac{\sin\theta\cos\theta}{D_1D_2}\right)
 \right].
 \label{eq:angular_kernel_free}
\end{equation}
The second term carries additional angular information:
its angular average vanishes, and $\nu_F\av{K_0}$
reproduces Eq.~\eqref{eq:chi0}.

For nonzero $F_0$ the two input fields acquire their dielectric
factors. The linear response to the angular source $J$,
obtained from the propagator of Sec.~\ref{sec:response},
dresses the outgoing leg. The combined density and interaction
vertices then give
\begin{equation}
 K_F(\theta)=\frac{1}{\varepsilon(Q_1)\varepsilon(Q_2)}
 \left[K_0(\theta)+
 \frac{F_0v_Fq\cos\theta}{D\varepsilon(Q)}\av{K_0}\right].
 \label{eq:angular_kernel_interacting}
\end{equation}
Its angular average $\nu_F\av{K_F}$ is the interacting
density susceptibility, Eq.~\eqref{eq:chi2}.

\subsection{Reconstructed angular deformation}

For the two-pulse protocol, we evaluate the input legs at
$Q_1=(-q_1,\omega_1)$ and $Q_2=(q_2,\omega_2)$,
so that $q=q_2-q_1$. To isolate continuum memory we retain
only the continuum part of the first propagator $g_{-q_1}$,
the full second propagator $g_{q_2}$, and finally project
the reconstructed deformation onto the continuum.
The projection is implemented by subtracting the zero-sound
pole components of the linear response.

Fourier transforming Eq.~\eqref{eq:angular_kernel_interacting},
the two terms in Eq.~\eqref{eq:angular_kernel_free} give the
deformation $h(\theta,t)$ before the outgoing dielectric dressing:
\begin{align}
 -\frac{m h(\theta,t)}{q_1q_2 B_1B_2}
 &=v_Fq\cos\theta\int_\tau^t\dd t'\,
 g_q^{(0)}(t-t')\nonumber\\
 &\quad\times g_{-q_1}(t')g_{q_2}(t'-\tau)\nonumber\\
 &\quad+\partial_\theta
 \left[\sin\theta\cos\theta\,
 g_{-q_1}(t)g_{q_2}(t-\tau)\right],
 \label{eq:angular_time_bare}
\end{align}
where $g_q^{(0)}$ is the free propagator in Eq.~\eqref{eq:g}.
The remaining term in Eq.~\eqref{eq:angular_kernel_interacting}
dresses only the angular average of $h$ through the outgoing
retarded propagator $g_q$. In the free limit,
Eq.~\eqref{eq:angular_time_bare} recovers Eq.~\eqref{eq:angular_echo}.

We now substitute the continuum and pole contributions in
Eq.~\eqref{eq:legs} and take the large-delay limit on the
order-$B_1B_2$ response at fixed $F_0$, $q_2/q_1$ and $\xi$.
In the time integral the two continuum phases refocus,
giving a factor $t-\tau$. After dividing out the common
factor $q_1q_2B_1B_2 v_Fq_1\tau/m$, the leading continuum
profile is $h_R(\theta)e^{-\ii\xi\cos\theta}$, with
\begin{equation}
 h_R(\theta)=-\ii\cos\theta\,|A_+|^2.
 \label{eq:ref_profile}
\end{equation}

For $F_0>0$ the zero-sound contribution of the second pulse
is nonresonant in the time integral. However, the angular
derivative in Eq.~\eqref{eq:angular_time_bare} acting on
the continuum phase of the first pulse produces a term
proportional to $t_e$. Using the residues of
Eq.~\eqref{eq:collective_weights}, the normalized residual
deformation at $t_e$ is
\begin{align}
 u_Z(\theta,t_e)={}&-\ii\frac{q_2}{q}\cos\theta\sin^2\theta\,
 A_- e^{\ii v_Fq_1t_e\cos\theta}\nonumber\\
 &\times\sum_{\eta=\pm1} C_\eta
 e^{-\ii\eta s_0v_Fq_1t_e}.
 \label{eq:residual_profile}
\end{align}
It originates from the total angular derivative, whose
angular average vanishes. By phase
mixing, its overlaps with the reference, refocused
and discrete profiles vanish at large delay, while
its angular norm remains finite. This residual deformation
is absent for attractive interactions.

\subsection{Fidelity}

To obtain the refocused deformation, we apply the outgoing
dielectric dressing to Eq.~\eqref{eq:ref_profile}.
For a continuum envelope $h(\theta)e^{-\ii\xi\cos\theta}$,
taking the retarded integral from $\xi=-\infty$ to the echo
time gives
\begin{equation}
 u_h(\theta)=h(\theta)+F_0\cos\theta
 \left\langle\frac{A_+(\theta')h(\theta')}
 {\cos\theta'-\cos\theta+\ii0}\right\rangle_{\theta'} .
 \label{eq:continuum_dressing}
\end{equation}
Its angular average is $\av{u_h}=\av{A_+ h}$.
In particular, the reference continuum deformation $u_{1,C}$
and the refocused deformation $u_R$ correspond, up to their
overall amplitudes, to the respective envelopes
$h_1=\cos\theta\,A_-$ and $h_R=-\ii\cos\theta\,|A_+|^2$.

The conservation of $\av{|u|^2}+F_0|\av{u}|^2$ under
Eq.~\eqref{eq:linear_u} provides a simple way to evaluate
their ordinary angular overlap. Evaluating the conserved
inner product at $\xi\to-\infty$ and at the echo time gives
\begin{equation}
 \av{u_{h_1}^*u_{h_2}}=
 \av{h_1^*h_2}-F_0\av{A_+h_1}^*\av{A_+h_2},
 \label{eq:appC_overlap}
\end{equation}
where the angular averages vanish by phase mixing at $\xi\to-\infty$.
Since the reference has zero mean, the required overlaps are
\begin{align}
 \av{|u_{1,C}|^2}&=\av{\cos^2\theta|A_+|^2},\nonumber\\
 \av{u_{1,C}^*u_R}&=-\ii(1+F_0)\av{\cos^2\theta|A_+|^4},
 \nonumber\\
 \av{|u_R|^2}&=\av{\cos^2\theta|A_+|^4}-F_0\mathcal E(0)^2,
 \label{eq:continuum_norms}
\end{align}
with $\mathcal E(0)$ given by Eq.~\eqref{eq:E}.
Using Eq.~\eqref{eq:weights}, the two angular integrals are
\begin{align}
 \av{\cos^2\theta|A_+|^2}
 &=\frac{1}{2(1+F_0+|F_0|)^2},
  \nonumber\\
 \av{\cos^2\theta|A_+|^4}
 &=\frac{1}{2(1+F_0)(1+F_0+|F_0|)^3}.
\end{align}
The initial continuum energy fraction is
$W_C=2\av{|u_{1,C}|^2}=(1+F_0+|F_0|)^{-2}$.
For $F_0>0$, substituting the residues of
Eq.~\eqref{eq:collective_weights} into
Eq.~\eqref{eq:residual_profile} and taking the squared angular norm gives
\begin{align}
 \av{|u_Z|^2}={}&
 \left(\frac{q_2}{q}\right)^2
 \frac{F_0^4}{2(1+F_0)(1+2F_0)^6}
  \nonumber\\
 &\times\big[3+(5F_0+1)\cos^2(s_0v_Fq_1t_e)\big].
\end{align}
Since the residual deformation is asymptotically orthogonal
to both $u_{1,C}$ and $u_R$, the continuum fidelity is
\begin{equation}
 \mathcal F_C(t_e)\simeq
 \frac{|\av{u_{1,C}^*u_R}|^2}
 {\av{|u_{1,C}|^2}
 (\av{|u_R|^2}+\av{|u_Z|^2})}.
 \label{eq:fidelity_C}
\end{equation}
Substitution of the evaluated overlaps and residual norm
into Eq.~\eqref{eq:fidelity_C} gives Eq.~\eqref{eq:fidelity_repulsive} for $F_0>0$
and Eq.~\eqref{eq:fidelity_attractive} for $-1<F_0\leq0$,
where $u_Z=0$. The same expressions yield the weak-interaction
and critical limits of Eqs.~\eqref{eq:fidelity_weak} and
\eqref{eq:fidelity_critical}. The large-delay limit is not uniform near
$F_0=0$. For repulsion, the uniform phase average is
$\overline{\mathcal F_C}=
\sqrt{\mathcal F_{C,\min}\mathcal F_{C,\max}}$.

For the double split-pulse protocol, the Fourier weights of
Eq.~\eqref{eq:notch} modify the two continuum envelopes
to $h_1=\cos\theta\,A_- w$ and
$h_R=-\ii\cos\theta\,|A_+|^2 w^2$, where $w$ is defined in
Eq.~\eqref{eq:split_weight}. The first is the continuum
reference referred to the center of the first pair of pulses.
The second pair eliminates the zero-sound component and hence
$u_Z$. Using these envelopes in Eqs.~\eqref{eq:appC_overlap}
and \eqref{eq:fidelity_C} yields Eq.~\eqref{eq:fidelity_split}.

\end{document}